\documentclass[sigconf]{aamas}

\usepackage{balance}
\usepackage{tabularx}
\usepackage{array}
\usepackage{booktabs}
\usepackage{nicefrac}
\usepackage{microtype}
\usepackage{xcolor}
\usepackage{graphicx}
\usepackage{mathtools}
\usepackage{algorithm}
\usepackage{algorithmic}
\usepackage{comment}
\usepackage{pifont}
\usepackage{mdframed}
\usepackage{multirow}
\usepackage{listings}
\newcommand{\cmark}{$\checkmark$}
\newcommand{\xmark}{$\times$}

\AtEndPreamble{%
  \theoremstyle{acmdefinition}
  
  \theoremstyle{remark}
  }

\graphicspath{{figures/}}

\makeatletter
\gdef\@copyrightpermission{
  \begin{minipage}{0.2\columnwidth}
   \href{https://creativecommons.org/licenses/by/4.0/}{\includegraphics[width=0.90\textwidth]{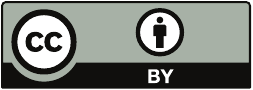}}
  \end{minipage}\hfill
  \begin{minipage}{0.8\columnwidth}
   \href{https://creativecommons.org/licenses/by/4.0/}{This work is licensed under a Creative Commons Attribution International 4.0 License.}
  \end{minipage}
  \vspace{5pt}
}
\makeatother

\setcopyright{ifaamas}
\acmConference[AAMAS 2027]{Proc.\@ of the 26th International Conference
on Autonomous Agents and Multiagent Systems (AAMAS 2027)}{3--7 May 2027}{Hanoi, Vietnam}{M.~Baldoni, F.~Fang, W.~Yeoh, N.~Yorke-Smith (eds.)}
\copyrightyear{2027}
\acmYear{2027}
\acmDOI{}
\acmISBN{}

\title{Threshold-Based Leader Selection \\in Heterogeneous LLM Agent Teams}

\author{Rongzhi Zhang}
\affiliation{
  \institution{University of Michigan}
  \city{Ann Arbor}
  \country{United States}}
\email{peterzrz@umich.edu}

\author{X. Jessie Yang}
\affiliation{
  \institution{University of Michigan}
  \city{Ann Arbor}
  \country{United States}}
\email{xijyang@umich.edu}

\author{Cong Shi}
\affiliation{
  \institution{University of Miami}
  \city{Coral Gables}
  \country{United States}}
\email{congshi@bus.miami.edu}

\begin{abstract}
Recent studies suggest that leadership structures can improve coordination in teams of large language model (LLM) agents, but appointing the wrong leader can significantly degrade team performance. This raises a key organizational question: not only who should lead, but when the evidence is strong enough to justify appointing a leader at all. However, in many existing LLM-based frameworks, leader selection is driven by episode-local judgments or unstructured long-horizon memory, which can be brittle under prompt variability and growing interaction histories. We propose a framework for robust leader selection in heterogeneous LLM-agent teams operating over repeated episodes. After each episode, an LLM Evaluator summarizes every agent's leadership-related behavior into a \emph{Leadership Performance Index} (LPI), which supports aggregation across episodes. A threshold-based appointment rule then commits to a leader only when the accumulated evidence is sufficiently strong. We provide theoretical guarantees that, under mild assumptions, our framework identifies the best agent with high probability and avoids costly appointments when no agent is a suitable leader. We evaluate the proposed framework in the Blocks World for Teams (BW4T) environment. The framework improves coordination efficiency and reduces task completion time compared with leaderless coordination and with ablations that remove cross-episode aggregation or thresholding, and it matches raw trajectory concatenation at substantially lower context overhead.
\end{abstract}


\begin{document}
\pagestyle{fancy}
\fancyhead{}
\maketitle

\section{Introduction}

Effective collaboration among groups of autonomous agents is critical in many modern intelligent systems, including drone operations, search-and-rescue missions, and connected automated driving \citep{chaimowicz2005deploying,queralta2020collaborative,wang2020multiagent}. However, as multi-agent systems scale in size and complexity, ineffective coordination and communication become the bottleneck to task performance \citep{wang_learning_2020, cemri_why_2025, kim_towards_2025}. To address this, recent work showcases that organized coordination structures, such as leadership hierarchies, can significantly improve performance by streamlining information flow and guiding decision-making \citep{pugliese2015emergence,guo2024embodied}.

The importance of leadership becomes more pronounced in heterogeneous teams, where agents differ in sensing quality, computational resources, or communication capabilities. This heterogeneity is intrinsic to many realistic settings, resulting from hardware diversity, partial failures, or intentional specialization \citep{parker_alliance_1998,parker2016multiple}. Without appropriate leadership mechanisms, these differences can hinder cooperation and degrade team performance \citep{huang_resilience_2025}.

Recent advances in large language models (LLMs) have introduced new opportunities to address these challenges. By enabling agents to communicate and reason using natural language, LLM-driven agents provide a flexible interface for cooperation in complex, partially observable environments. This capability has motivated growing interest in using LLMs to support planning, coordination, and role differentiation in multi-agent systems, suggesting a promising pathway for leader selection that adapts to both team composition and environmental dynamics \cite{li2023tom,mandi2023roco,zhang2024proagent,zhang2024modular,chen2024agentverse,chen2024scalable,zhu2025multiagentbench}.

Despite their promise, leveraging LLMs for leader selection in multi-agent systems presents fundamental challenges. First, LLM performance has been shown to be highly sensitive to long and noisy contexts, where relevant information may be diluted as context length increases \cite{liu2023lost,shi2023distracted}, a setting that naturally arises in multi-agent environments with rich interaction histories. In existing approaches, team leadership is often organized by treating the LLM as a black-box that selects a leader based on such accumulated context. As a result, salient contextual signals may be omitted, potentially degrading the accuracy of leadership decisions and limiting the interpretability of the factors that drive leader selection. Second, LLM outputs can exhibit substantial variability even under minimally perturbed prompts \cite{he2024promptformatting,mee2025sameprompt}. In multi-agent systems, such variability can induce divergent agent behaviors or coordination strategies across runs, even when agents' underlying capabilities remain unchanged. This divergence can destabilize leadership selection over time, leading to suboptimal leader choices and degraded team performance in long-horizon settings. 

In this paper, we propose a framework for robust leader selection in heterogeneous LLM-agent teams operating over repeated episodes, where leader appointment is treated as an evidence-based decision such that the team appoints a leader only when accumulated evidence is sufficiently strong.
Building on existing LLM-based multi-agent architectures, we augment the system with a leadership evaluation mechanism that assigns numerical Leadership Performance Index (LPI) scores to each agent. These scores provide an interpretable signal that captures agent performance from rich interaction histories. They also enable agent evaluation over long horizons by supporting cross-episode aggregation, reducing the impact of variability in individual LLM outputs. A threshold-based appointment rule then commits to a leader only when the accumulated evidence is sufficiently strong and otherwise keeps the team leaderless, which prevents the premature appointment of a weak leader in stochastic environments.

This work makes three contributions.
(1) We introduce an Evaluator module that compresses each episode's interaction history into an explicit, low-dimensional leadership state, the LPI, which can be aggregated across episodes. Unlike leader selection based on episode-local judgments or on raw trajectories that grow with the interaction history, this state supports efficient long-horizon reasoning without information overload.
(2) Building on this state representation, we propose a \emph{threshold-based leader selection rule} that appoints the highest-scoring agent only when its running-average LPI reaches a threshold, and otherwise preserves a leaderless coordination structure. We further develop practical strategies for setting this threshold and prove that, under mild assumptions, the rule identifies the best agent with high probability.
(3) Through simulations in the Blocks World for Teams (BW4T) environment, we show that the proposed framework improves coordination efficiency and reduces task completion time compared with leaderless baselines, while matching raw trajectory concatenation with much less context overhead. Ablation studies further show that it outperforms variants that remove cross-episode aggregation or thresholding, highlighting the benefits of these two components in our framework. Proofs, prompt templates, and additional results are given in the appendix, which is provided as supplementary material.

\section{Related Work}
\subsection{LLM Agents}
Large language models (LLMs) are increasingly used as high-level task planners for autonomous agents, generating structured action sequences from natural-language task descriptions. This capability is grounded in the observation that LLMs exhibit strong few-shot and zero-shot generalization, allowing them to reason about new tasks without task-specific training \citep{brown2020gpt3, kojima_large_2022, song2023llmplanner}. Building on this foundation, prior work shows that LLMs can generate task plans by reasoning over task constraints, feasible actions, and value-based objective functions to produce ordered sequences of actions~\citep{huang2022zeroshotplanners, ahn2022doasican}.

Multiple subsequent works have studied how robotic agents perform task planning in simulated and real-world settings through interaction with large language models \citep{singh2023progprompt,wu2023tidybot, liu_llmp_2023, wang_voyager_2023, wang_describe_2023}. In these frameworks, agents use a perception module to extract task-relevant observations and construct a context-based prompt that serves as input to the LLM. The LLM then reasons over this prompt to produce the next action or a high-level plan to be executed by the agent. Many studies further model this process as a reinforcement-learning-like loop by incorporating a memory module that records past interactions, allowing the agent to refine its belief about the partially observable environment and progressively improve LLM-driven task planning through iterative feedback \citep{huang2022innermonologue,yao2022react, sun2023adaplanner,zhu2023ghost,zhang2024modular}.

\subsection{LLM-Based Multi-Agent Collaboration}
Multi-agent collaboration with LLM-driven agents has been studied extensively, with coordination achieved through dialogue, negotiation, and role specialization. Early work examines two-agent interaction such as debate or negotiation to improve reasoning quality or task completion via iterative back-and-forth communication \citep{li2023tom,mandi2023roco,du_improving_2024,wu2024autogen,liang2024encouraging}. More recent research extends these ideas to larger teams with specialized or heterogeneous skills \citep{hong_metagpt_2023, zhang2024proagent, qian_chatdev_2024, yu_fincon_2024, zhu2025multiagentbench}. A common way to handle heterogeneity in this literature is talent selection, in which the system activates the subset of agents whose tools or competencies best match the task \citep{chen2024agentverse, liu2024dynamic, li_metaagents_2025, mishra_teammedagents_2025}, or decomposes the task into subtasks allocated by capability, as in SMART-LLM \citep{kannan2024smartllm}.

Several other studies examine how organizational structure affects coordination. \citet{chen2024scalable} compare centralized and decentralized coordination and show that design choices affect scalability, robustness, and performance, and \citet{guo2024embodied} show that leadership hierarchies, including elected leaders, can improve coordination efficiency over unstructured collaboration. These prior explorations primarily focus on the impact of different hierarchical structures on team coordination, rather than on robustly identifying the optimal leader within a given structure. In contrast, our work focuses on developing a principled approach for identifying effective leaders over time in heterogeneous teams.

\subsection{Reputation, Role Assignment, and Abstention}
Deciding which agents to rely on has long been studied in multi-agent systems. Trust and reputation models estimate how trustworthy a potential partner is from numeric ratings of past interactions. FIRE, for example, combines an agent's direct experience, witness reports from other agents, and role-based rules \citep{huynh2006fire}. Task and role allocation in multi-robot teams assigns agents to roles according to their estimated capabilities \citep{gerkey2004taxonomy}, and ad hoc teamwork studies how an agent can coordinate with teammates whose abilities are not known in advance \citep{stone2010adhoc}. A separate line of work studies decision rules that abstain when evidence is weak, such as classification with a reject option \citep{chow1970optimum} and thresholding bandits, which identify the arms whose means exceed a given level \citep{locatelli2016optimal}. In these studies, agent scores are typically derived from numeric ratings of interaction outcomes, task utilities, or predefined capability estimates. We extend this idea to LLM-based multi-agent systems, where the LPI is inferred by an LLM from natural-language interaction histories and used to decide whether, and whom, to appoint as leader.

\section{Methods} 
\subsection{Task Environment}
\begin{figure*}[!t]
    \centering
    \includegraphics[width=0.48\textwidth]{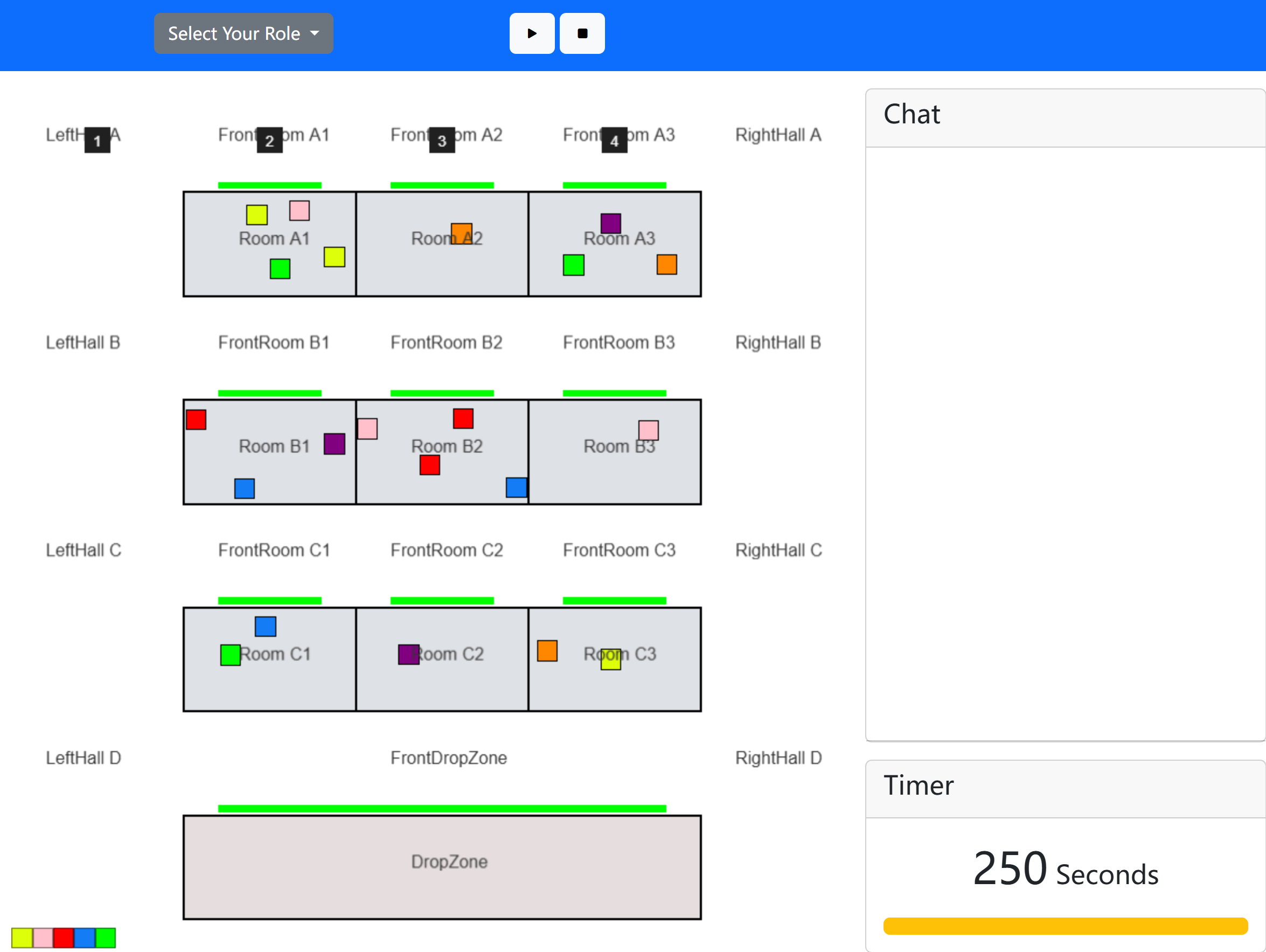}
    \hfill
    \includegraphics[width=0.48\textwidth]{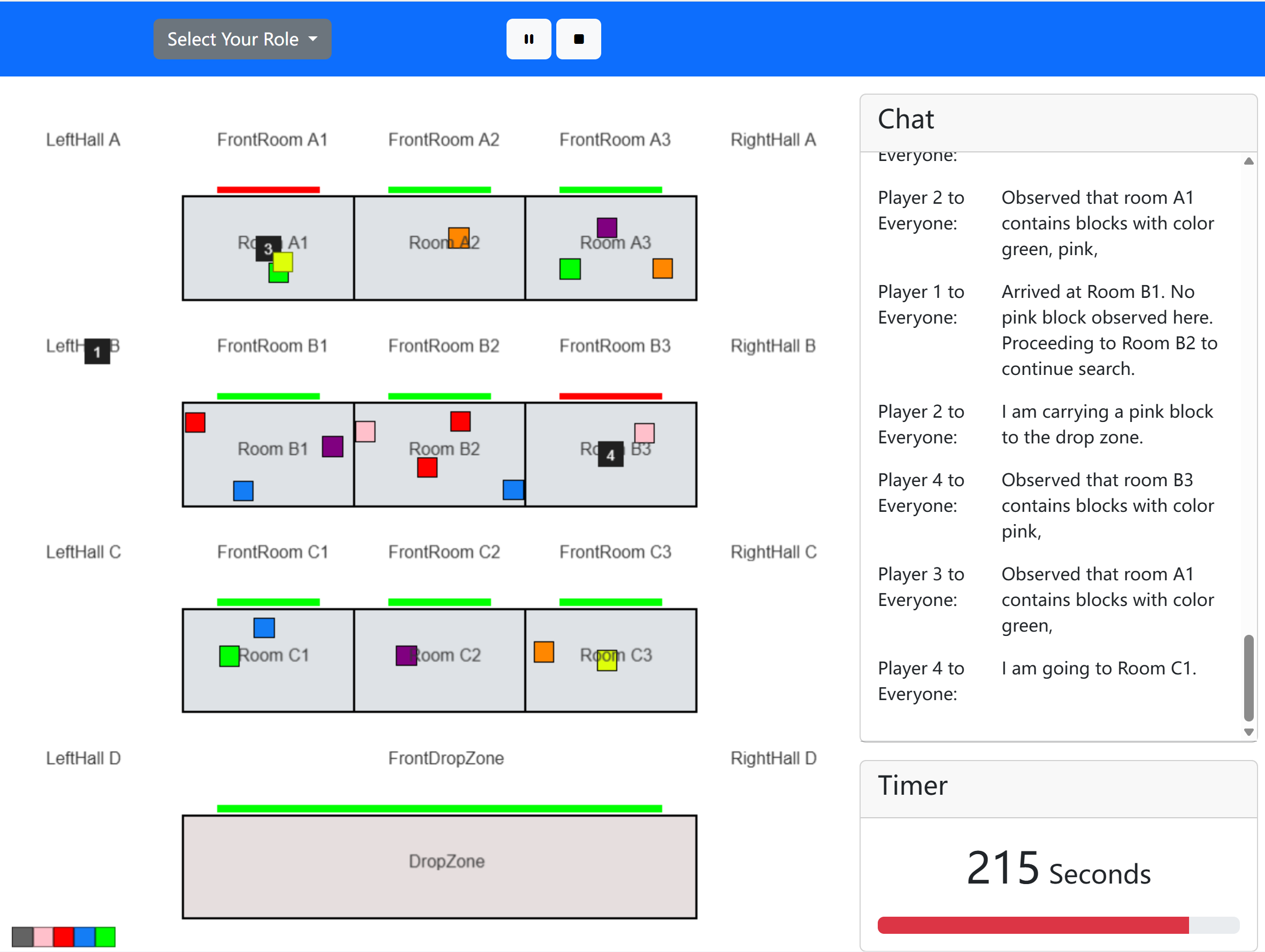}
    \caption{Blocks World for Teams (BW4T) environment.
    \textbf{Left:} Initial state with randomized block distribution, agent spawn locations, and the target sequence (yellow $\rightarrow$ pink $\rightarrow$ red $\rightarrow$ blue $\rightarrow$ green) on the bottom-left corner.
    \textbf{Right:} Mid-episode state with agents coordinating via the shared chat. The yellow block has been delivered to the drop zone and is therefore grayed out in the target sequence. Each agent can observe the colored blocks \textbf{only after} entering a room.}
    \label{fig:bw4t_environment}
    \Description{Two screenshots of the BW4T environment showing nine rooms, four agents, the drop zone and the target color sequence.}
\end{figure*} 

We conducted experiments on the \textit{Blocks World for Teams} (BW4T) testbed \citep{johnson2009joint, harbers2011explanation, chung2025trust}, a simulation environment widely used to study coordination and interaction in team settings. The environment consists of multiple rooms containing randomly distributed colored blocks. At the start of each task, four agents spawn with no prior knowledge of block locations. In each task episode, agents must transport five blocks to a designated drop zone following a randomly generated color sequence (Figure~\ref{fig:bw4t_environment}). To enforce efficiency, each episode has a time limit of 250 time steps.

Each agent can observe the colored blocks only after entering a room. Successful completion requires agents to explore rooms to locate the required blocks and deliver them in a specified order. Throughout task execution, agents communicate via a shared public chat interface to exchange information about block locations, report their status, and coordinate subtask allocation. Upon completion, the team reflects on performance outcomes to iteratively refine its coordination protocol for the subsequent episode. This iterative process allows the team to develop a leadership structure based on previous interactions. 

\paragraph{Heterogeneous multi-agent team.}
To reflect capability differences commonly observed in real-world multi-agent systems, we introduce structured heterogeneity among the agents. Agent 1 has no imposed limitations and serves as a baseline. Agent 2 exhibits degraded communication, rarely sending or responding to messages, consistent with bandwidth limitations. Agent 3 experiences difficulties in identifying block colors due to a miscalibrated sensor. Agent 4 operates with reduced movement speed, reflecting power constraints that limit task execution efficiency. These asymmetric capabilities are known only to the agents themselves and must be inferred by the rest of the system from behavior, which makes effective leader identification both challenging and critical for team performance.

\subsection{Intra-Episode Multi-Agent Architecture}
Our system builds on the modular LLM-agent architecture introduced by \citet{zhang2024modular}, originally developed for two-agent collaboration. We adapt this framework to our setting with several lightweight modifications to support larger team sizes and longer task horizons. Within each episode, each agent periodically queries LLM-driven modules using its current perceptual state, local memory, recent communication context, and the current leadership strategy prompt as input. Action selection and communication are implemented as two separate LLM calls. The Actor module selects the next high-level action, while the Communicator module generates messages for the shared team chat. Implementation details of these adaptations are provided in Appendix~B.1.

\subsection{Inter-episode Framework for Improving Leadership Structure}

\begin{figure*}[!t]
    \centering
    \includegraphics[width=0.9\textwidth]{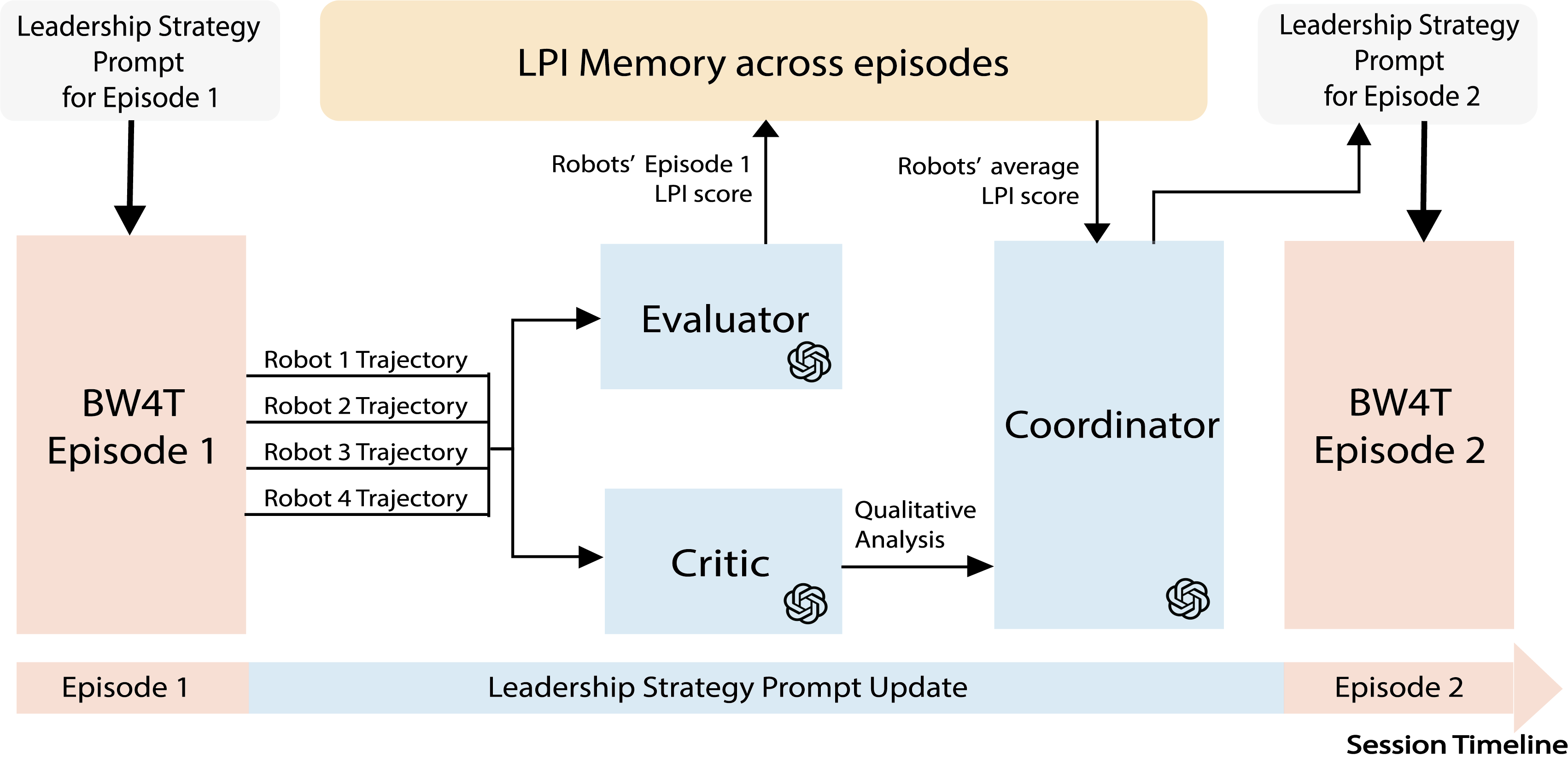}
    \caption{Overview of the inter-episode update loop. Each BW4T episode generates action and dialogue trajectories for all agents, which are processed by the Evaluator and Critic modules. The Coordinator synthesizes these assessments, applies the threshold-based decision rule, and issues an updated leadership strategy prompt for the subsequent episode.}
    \Description{Flow diagram of one inter-episode update. The trajectories of the four agents from episode 1 go to the Evaluator and the Critic. The Evaluator writes each agent's LPI score to an LPI memory across episodes. The Coordinator receives the agents' average LPI scores from this memory and the Critic's qualitative analysis, and produces the leadership strategy prompt for episode 2. A timeline along the bottom shows episode 1, the prompt update and episode 2.}
    \label{fig:architecture}
\end{figure*}

We propose an inter-episode framework to iteratively refine team coordination through three LLM modules: \textit{Critic}, \textit{Evaluator}, and \textit{Coordinator} inspired by \citep{zhou_large_2022, yang_large_2023, shinn_reflexion_2023}. This framework revolves around the \emph{Leadership Strategy Prompt}: a structured directive provided to the team at the start of an episode that defines the leadership structure and role assignment for each agent (Figure~\ref{fig:architecture}).

At the conclusion of each episode, the framework updates this strategy through a three-stage pipeline. The Critic module generates qualitative feedback by analyzing each agent's coordination efficiency. The Evaluator provides quantitative assessments by translating agent trajectories and task outcomes into performance metrics. Finally, the Coordinator synthesizes the qualitative and quantitative insights to revise the leadership strategy prompt for the subsequent episode. 

\textbf{LLM Critic.} The Critic module generates qualitative assessments of each agent's performance in the previous episode. Its inputs include the testbed configuration, complete dialogue history, each agent’s sequence of actions, and the final task outcomes. Based on these, the Critic produces a textual summary of strengths, weaknesses, and notable events. This narrative representation provides interpretability and context for subsequent modules. 

\textbf{LLM Evaluator.} Leadership capabilities have traditionally been assessed through qualitative peer ratings, surveys, or post-task questionnaires \citep{taggar2002individual, carson_shared_2007}; yet these methods often provide low-fidelity, subjective snapshots. More recent approaches leverage LLMs to extract richer behavioral evidence directly from task execution trajectories \citep{guo2024embodied}. However, these methods typically rely on feeding raw interaction histories from all previous episodes into the model, which incurs substantial computational overhead and is prone to context dilution. Nevertheless, as the complete absence of historical context can severely impair multi-agent performance \cite{kannan2024smartllm}, there remains a critical need for an encoding that is both information-rich and computationally efficient.

We address these limitations by introducing an \emph{Evaluator} module that maintains an explicit, low-dimensional leadership state across episodes. Rather than reprocessing raw interaction trajectories, the module compresses behavioral evidence from each episode into a structured \textbf{Leadership Performance Index (LPI)}, defined on a scale from 0 to 10, which is then integrated into a running average over episodes. This representation provides a high-fidelity numerical summary of an agent’s leadership capability while avoiding the computational and contextual overhead of unbounded trajectory concatenation. The LPI is defined as:
\begin{equation}
LPI = \alpha P + \beta I + \gamma A + \delta D + \epsilon C,
\end{equation}
where the components $P$ (Performance), $I$ (Influence), $A$ (Adaptability), $D$ (Decision-making), and $C$ (Communication) capture key dimensions of leadership identified in organizational behavior literature \citep{wolfram_cox_revisiting_2022, rennie_communication_2023, gardner2024leadership}. In our experiments, we use equal weighting ($\alpha=\beta=\gamma=\delta=\epsilon=0.2$) as a neutral default, reflecting that BW4T testbed requires a balanced combination of the key leadership dimensions. Appendix D provides a sensitivity analysis showing that alternative weight configurations preserve the main leadership trend while shifting leader frequencies in interpretable ways.

Beyond computational efficiency, the running average LPI ensures robustness against episodic noise. Since single-episode assessments are often skewed by stochastic task outcomes, aggregating LPI scores across the session smooths short-term fluctuations and reduces variance. This cumulative measure provides a more reliable estimation of an agent's persistent leadership capability, serving as the primary metric for the Coordinator's leadership selection in subsequent episodes. 

\textbf{LLM Coordinator.}
The Coordinator updates the Leadership Strategy Prompt by integrating each agent's running average LPI scores with the Critic’s qualitative assessment. 

The LPI scores provide a quantitative basis for leader selection through a \emph{threshold-based leadership mechanism}, which determines \emph{who} assumes leadership in the subsequent episode. This mechanism is grounded in leadership theories that conceptualize leadership as a social process that develops from accumulated influence and mutual role recognition, rather than from instantaneous performance \citep{hollander1964leaders, derue2010leadership}. In this view, a member is accepted as leader only after sustained evidence of contribution exceeds a threshold of group acceptance.

We formalize this process by introducing a leadership threshold $\tau$. At each episode, the Coordinator determines leadership by comparing agents’ running-average LPI scores to a threshold $\tau$. If one or more agents reach the threshold, the agent with the highest score is appointed leader for the subsequent episode. If no agent meets the threshold, no formal leader is assigned and the team operates under a collaborative coordination structure with shared decision-making and role differentiation. 

Once the leadership structure has been determined, the Critic’s qualitative output guides \emph{how} leadership should be exercised in the next episode. In particular, the Coordinator uses the Critic’s feedback to generate role-specific strategy instructions--for example, suggesting adjustments in coordination patterns or task responsibilities based on observed team shortcomings. These instructions are incorporated as part of the leadership strategy prompt for the next episode, thereby completing the inter-episode adaptation loop.

\subsection{Threshold-Based Leadership}
\label{subsec:threshold}

The leadership threshold $\tau$ regulates when the team appoints a formal leader. Rather than selecting a leader after every episode, the Coordinator appoints a leader only when an agent's accumulated leadership evidence is sufficiently strong. This is important because single-episode LPI scores can be noisy: a weaker agent may receive a high score due to favorable task conditions, while a strong agent may temporarily underperform. Threshold-based leadership appointment filters these fluctuations by requiring the running-average LPI score to exceed a threshold before leadership is assigned.
\paragraph{Problem formulation.}
At the beginning of episode $t$, each agent $i\in\{1,\ldots,N\}$ has a running-average Leadership Performance Index score
\begin{equation}
\bar S_i(t-1)
=
\frac{1}{t-1}\sum_{s=1}^{t-1} S_i(s),
\end{equation}
where $S_i(s)\in[0,10]$ denotes the LPI score assigned to agent $i$ after episode $s$. Let $\tau_t$ denote the leadership threshold used at episode $t$. Given $\tau_t$, the Coordinator appoints the agent with the highest running-average LPI among those exceeding the threshold
\begin{equation}
\ell_t =
\begin{cases}
\arg\max_i \bar S_i(t-1), & \text{if } \max_i \bar S_i(t-1)\geq \tau_t,\\
0, & \text{otherwise,}
\end{cases}
\end{equation}
where $\ell_t=0$ denotes the leaderless coordination mode.

This dynamic formulation highlights the central tradeoff in threshold-based leadership appointment. A low threshold allows a leader to be appointed quickly, but increases the risk of appointing a suboptimal leader based on noisy early evidence. A high threshold reduces this risk, but may delay or suppress leadership even when a capable leader exists. Thus, an effective threshold should be high enough to filter transient LPI spikes from suboptimal agents while remaining attainable for a persistently capable agent.

\paragraph{Constant threshold policy.}
Choosing an episode-specific threshold $\tau_t$ optimally would require the knowledge of the running-average score distributions and the leader-dependent costs (Appendix~A.1). We therefore study the constant-threshold policy $\tau_t\equiv\tau$, which applies a fixed evidence requirement throughout the session.

We first ask when this rule appoints the agent with the highest LPI. Let $i^\star$ denote the agent with the highest expected LPI and $n=t-1$ the number of evaluated episodes before episode $t$. We assume that, given the history, the expected LPI of $i^\star$ stays above a level $L^\star$ and the expected LPI of every other agent $k$ stays below a level $U_k$, with $U_-:=\max_{k\neq i^\star}U_k<L^\star$, and that the scores fluctuate around these expectations with sub-Gaussian scale $\sigma$ (Assumption~A.1). For a threshold $\tau$ between the two levels, let $\Delta(\tau)=\min\{L^\star-\tau,\ \tau-U_-\}$ be its margin.

\begin{theorem}[High-probability selection]\label{thm:threshold_concentration}
Under Assumption~A.1, for every $\tau\in(U_-,L^\star)$,
\[
\mathbb P(\ell_t\neq i^\star)\le N\exp\!\big(-n\,\Delta(\tau)^2/(2\sigma^2)\big).
\]
\end{theorem}

The proof bounds how far each agent's running-average LPI can drift from its expected level, using the Azuma--Hoeffding inequality \cite{azuma1967,hoeffding1963}, and takes a union bound over the agents (Appendix~A.2). Aggregating LPI scores across episodes therefore makes the appointment of the highest-scoring agent increasingly reliable as evidence accumulates.

A threshold also decides how often the team stays without a leader. Whenever no agent's running-average LPI reaches $\tau$, the rule \emph{abstains} from appointing and the team coordinates leaderlessly. Whether a higher threshold helps therefore depends on how costly a wrong leader is compared with having no leader. Let $c_i$ be the expected cost of an episode led by agent $i$ and $c_0$ that of a leaderless episode. We assume that these expected costs depend only on who leads, not on the score history or threshold that produced the appointment (Assumption A.2). This reflects that an agent's effectiveness as a leader stems mainly from its inherent capabilities, which stay the same across episodes.

\begin{proposition}[Effect of the threshold]\label{prop:stat}
Raising $\tau$ at a given episode makes every appointment weakly less likely and leaderless coordination weakly more likely. Hence the cost-minimizing threshold weakly increases when every $c_i-c_0$ increases.
\end{proposition}

To quantify the trade-off, we consider the case where $c_{i^\star}\le c_j$ for every $j$, including $j=0$. Then $A=c_0-c_{i^\star}\ge0$ is the extra cost of a leaderless episode when $i^\star$ could have led, and $B_k=c_k-c_{i^\star}\ge0$ is the extra cost of appointing agent $k$ instead.

\begin{proposition}[Wrong-leader and no-leader trade-off]\label{prop:regret}
Under Assumptions~A.1 and~A.2, for every $\tau\in(U_-,L^\star)$, the regret $R_t(\tau)=\mathbb E[C_t(\tau)]-c_{i^\star}$ satisfies
\[
R_t(\tau)\le\underbrace{A\,e^{-n(L^\star-\tau)^2/(2\sigma^2)}}_{\text{no leader}}+\underbrace{\textstyle\sum_{k\neq i^\star}B_k\,e^{-n(\tau-U_k)^2/(2\sigma^2)}}_{\text{wrong leader}}.
\]
\end{proposition}

The proof is given in Appendix~A.3. The bound makes the trade-off behind the threshold explicit. Each term pairs the cost of an error with a bound on how likely that error is. Raising $\tau$ makes a weaker agent's running-average LPI less likely to reach the threshold, which shrinks the wrong-leader terms, but it also makes the appointment of $i^\star$ more likely to be delayed, which enlarges the no-leader term. The best threshold therefore balances the cost of a wrong leader against the cost of having no leader. It lies near the middle of $(U_-,L^\star)$ when the two errors are equally costly, and it rises as wrong appointments become more costly. Both terms vanish as $n$ grows, so the choice of threshold matters most early in a session, when evidence is still scarce. When no agent is worth appointing and every agent's expected LPI stays below $\tau$, the rule instead converges to leaderless coordination, and its regret also vanishes (Appendix~A.3).

\paragraph{Adaptive threshold tuning.}
The best constant threshold is generally unknown before deployment, and finding it by exhaustive experimentation is expensive. We therefore propose a method to tune $\tau$ online by treating the choice of threshold as a multi-armed bandit, in which each candidate in a finite set $\mathcal T_K=\{\tau^{(1)},\ldots,\tau^{(K)}\}$ is an arm and the reward reflects team efficiency. Arms are selected with UCB-V \cite{audibert2009ucbv}, a variance-aware upper confidence bound (UCB) algorithm. Episodes are grouped into epochs of $m=5$ episodes, and one threshold is used throughout an epoch. Each episode yields a normalized efficiency reward $R=1-\min\{C/C_{\max},1\}\in[0,1]$, with $C_{\max}=250$. At the start of epoch $e$ the rule selects
\[
k_e\in\arg\max_k\Big\{\hat\nu_k+\sqrt{\tfrac{2\,\hat V_k\log e}{n_k}}+\tfrac{3\log e}{n_k}\Big\},
\]
where $\hat\nu_k$ and $\hat V_k$ are the empirical mean and variance of the $n_k$ per-episode rewards collected under $\tau^{(k)}$. We note that each arm $\tau^{(k)}$ is rested, keeping its own LPI averages and strategy prompt between selections. Appendix~A.4 discusses UCB-V's regret guarantee in an idealized stationary setting.

\section{Experimental setup} \label{implementation_details}

\paragraph{Implementation Details} All LLM modules queried the GPT-5-mini language model \citep{openai2026gpt5mini}. See Appendix C for their prompts. We configured medium reasoning effort for inter-episode modules (Critic, Evaluator, Coordinator) and low effort for intra-episode modules (Actor, Communicator) to ensure rapid, realistic execution.

\begin{figure*}[!t]
    \centering
    \begin{minipage}[t]{0.42\textwidth}
        \centering
        \includegraphics[width=\linewidth]{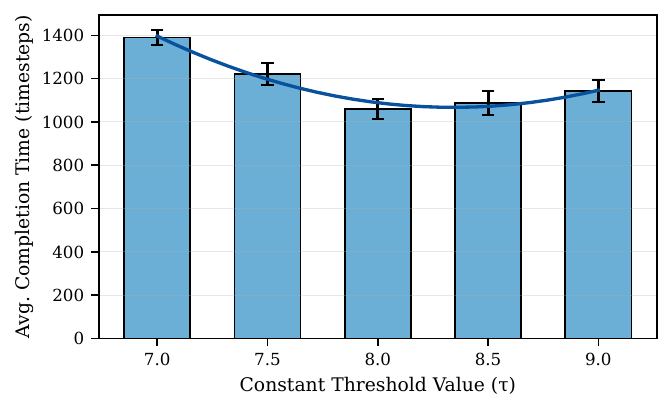}

        \vspace{0.2em}
        \small (a) Cumulative completion time.
    \end{minipage}
    \hspace{0.06\textwidth}
    \begin{minipage}[t]{0.42\textwidth}
        \centering
        \includegraphics[width=\linewidth]{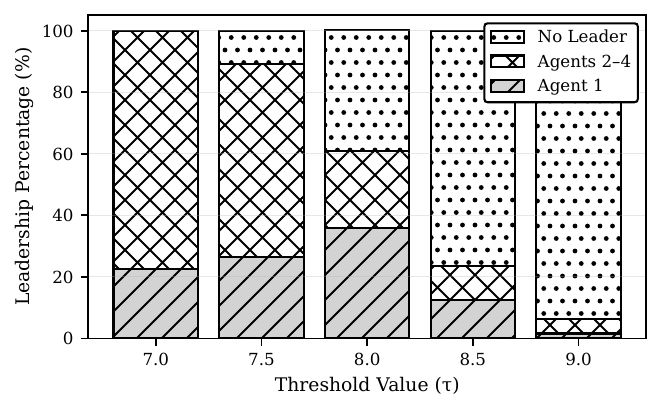}

        \vspace{0.2em}
        \small (b) Leadership distribution.
    \end{minipage}

    \caption{Effect of constant leadership thresholds.
(a) Average cumulative completion time over eight-episode sessions. Error bars denote standard errors across independent sessions.
(b) Leadership assignment distribution across thresholds.}
\Description{Two bar charts over constant thresholds 7.0, 7.5, 8.0, 8.5 and 9.0. The left chart shows average cumulative completion time with standard error bars, which follows a U shape with its minimum at 8.0. The right chart shows stacked bars of the share of episodes led by Agent 1, led by Agents 2 to 4, or without a leader. Leaderless episodes become more frequent as the threshold rises, and episodes led by Agents 2 to 4 become less frequent.}
    \label{fig:threshold_combined}
\end{figure*}

\paragraph{Evaluation Metrics} All experiments were conducted in simulation using the BW4T environment in \emph{sessions} consisting of a fixed number of consecutive episodes. Within a session, the leadership strategy prompt is updated across episodes, allowing LPI scores to stabilize over a finite horizon as variability diminishes. This session-based evaluation mitigates variability arising from early-episode uncertainty and provides a consistent basis for comparing threshold-selection mechanisms. For each session, we aggregate the total task completion time in the number of time steps across all episodes. Reported results are obtained by averaging these aggregated costs over multiple independent sessions.

\section{Results and discussion}

\subsection{LPI Validation}
\label{subsec:lpi_validation}

Before evaluating leader selection, we test whether the LPI provides a robust estimate of leadership. Since Agent~1 is the only agent without an imposed limitation, we measure the effectiveness of a score by how often it ranks Agent~1 highest. We simulated 260 episodes in the BW4T environment with the same agent profiles, covering all leadership conditions (Appendix~I). Following reputation and task-allocation methods (Section~2.3), which rate agents from records of their task activity and outcomes \citep{huynh2006fire,gerkey2004taxonomy}, we compare the LPI with three kinds of numeric score. The first are individual activity counts from the simulator log, such as blocks stacked, rooms checked and messages sent. The second is a composite that sums the task-related counts after standardizing them within each episode, and the third is team performance, which scores an agent by the team's completion time in the episodes it led. To measure how well each score accumulates evidence, we repeatedly draw $k$ episodes at random, average each agent's score over them, and record whether Agent~1 obtains the highest average. Table~\ref{tab:lpi_validation} reports how often each score ranks Agent~1 highest.

We first examine whether the LPI can identify the most capable agent from leaderless episodes. In a single episode, every score identifies Agent~1 only slightly more often than chance (at most 39\%), confirming that individual episodes are too noisy to support leader selection on their own. Once leaderless episodes are pooled, the LPI identifies Agent~1 most often, reaching 77\% with 16 episodes with a statistically significant advantage over every other score except pickups. The numeric scores fall short for two reasons. Each activity count reflects only one aspect of behavior, and each limitation affects only some of them. Agent~3, for example, matches Agent~1 in messages sent, rooms checked and cells moved, so none of these counts can reliably single out Agent~1. The composite combines the counts with equal weights and is therefore more comprehensive, but it still captures only what can be counted, whereas the LPI takes the full interaction trajectory as input and can account for what each agent communicated and decided.

We next consider episodes in which a leadership structure exists, with each agent leading equally often. Most scores do better in this setting, since taking the leader role exposes differences in capability that remain hidden when no one leads, such as the quality of an agent's plans and instructions. The LPI again identifies Agent~1 most often, reaching 83\% with 16 episodes, with a statistically significant advantage over team performance. Team performance identifies Agent~1 in only 44\% of draws, likely because completion time is a noisy team-level outcome that reflects an agent only in the episodes it leads, whereas the LPI scores every agent in every episode. Overall, aggregating the LPI across episodes turns a noisy per-episode judgment into a reliable estimate of the most capable agent, which supports its use for leader selection. We also show in Appendices~E and~F that the Evaluator produces consistent LPI scores across repeated evaluations and prompt variants.

\begin{table}[t]
  \caption{Identification rate of Agent~1 for each score (chance $0.25$), averaged over $k$ leaderless episodes or 16 led episodes with each agent leading four. Team performance is a scoring method defined only for led episodes.}
  \label{tab:lpi_validation}
  \centering
  \small
  \setlength{\tabcolsep}{4pt}
  \begin{tabular}{lcccc}
    \toprule
    & \multicolumn{3}{c}{Leaderless, $k$} & Led \\
    \cmidrule(lr){2-4}
    \textbf{Score} & 1 & 8 & 16 & 16 \\
    \midrule
    \textbf{LPI (ours)} & 0.38 & \textbf{0.65} & \textbf{0.77} & \textbf{0.83} \\
    Composite activity & 0.34 & 0.46 & 0.48 & 0.72 \\
    Blocks stacked & 0.34 & 0.44 & 0.50 & 0.70 \\
    Pickups & 0.35 & 0.50 & 0.57 & 0.67 \\
    Rooms checked & 0.29 & 0.35 & 0.33 & 0.29 \\
    Cells moved & 0.32 & 0.45 & 0.49 & 0.55 \\
    Messages sent & 0.39 & 0.41 & 0.41 & 0.45 \\
    Team performance & -- & -- & -- & 0.44 \\
    \bottomrule
  \end{tabular}
\end{table}

\subsection{Qualitative Analysis of Coordination Efficiency}
We investigate the impact of leadership on coordination efficiency through a qualitative analysis of agent communication logs (see Figure~\ref{fig:qualitative_case_study} in Appendix~G).   Examination of interaction traces suggests that an effective leader improves coordination by allocating tasks strategically and guiding decisions, which reduces the redundant actions observed in leaderless and suboptimal-leader settings.

\subsection{Leadership and Performance Trends Under Constant Thresholds}

We then study the effect of different \emph{constant} thresholds on overall team task performance. Experiments are organized into sessions of eight consecutive task episodes. For each threshold value, we run 30 independent sessions and report performance aggregated at the session level.

Figure~\ref{fig:threshold_combined} shows how the constant leadership threshold affects both cumulative completion time and leadership assignment. Figure~\ref{fig:threshold_combined}(a) exhibits a U-shaped trend, with the lowest mean completion time at $\tau=8.0$. Figure~\ref{fig:threshold_combined}(b) explains this pattern through the induced leadership distribution. At low thresholds, leaders are appointed frequently, and suboptimal agents can pass the threshold and lead prematurely. At high thresholds, appointments are largely suppressed. The intermediate threshold $\tau=8.0$ balances these two failure modes, and at this threshold Agent~1 leads more episodes than the other three agents combined. This matches Theorem~\ref{thm:threshold_concentration}, which shows that the highest-scoring agent is appointed most reliably when an intermediate threshold maximizes the margin $\Delta(\tau)$.

The two extreme thresholds serve as baselines within our framework. At $\tau=7.0$, the threshold never binds, because the highest running-average LPI never fell below 7 in our runs, so a leader is appointed in every episode even when the evidence is weak. This setting therefore uses aggregated LPI scores without an effective threshold. It yields the highest completion time of all tested thresholds, and moving to $\tau=8.0$ lowers mean completion time by 24\%. This thus indicates that aggregated LPI scores improve coordination mainly when paired with a threshold that can withhold appointment. At $\tau=9.0$, by contrast, the running-average LPI rarely reaches the threshold, and the team coordinates without a leader in almost every episode. Our method outperforms this leaderless baseline by appointing a capable leader once the evidence is strong enough. Even so, we note that $\tau=9.0$ still yields a lower completion time than $\tau=7.0$, suggesting that leaderless coordination can be preferable to frequent but ineffective leadership.

\begin{table}[!t]
  \caption{Constant and UCB-V threshold comparison over 90 episodes. Lower cumulative completion time indicates better performance.}
  \label{tab:ucb_threshold}
  \centering
  \small
  \renewcommand{\arraystretch}{1.08}
  \begin{tabular}{lc}
    \toprule
    \textbf{Threshold policy} & \textbf{Cumulative time} \\
    \midrule
    Fixed $\tau=7.0$ & $13982.3 \pm 245.83$ \\
    Fixed $\tau=8.0$ & $\mathbf{12068.2 \pm 224.65}$ \\
    Fixed $\tau=9.0$ & $13923.5 \pm 201.18$ \\
    UCB-V            & $13261.2 \pm 255.85$ \\
    \bottomrule
  \end{tabular}
\end{table}

\subsection{Constant vs. UCB-V Thresholds} 
\label{sec5.3}
Next, we investigate the efficacy of UCB-V threshold selection and compare it against constant-threshold baselines. 
All experiments in this study are conducted over 30 sessions of 90 consecutive episodes, with the UCB-V policy updated every epoch of five episodes. 
We adopt this relatively long horizon to ensure sufficient warm-up, allowing each candidate threshold to be explored at least once before the UCB-V mechanism begins to favor more promising options. The UCB-V policy operates over a discrete action set consisting of threshold values $\tau \in \{6, 6.5, 7, 7.5, 8, 8.5, 9\}$. 

Table~\ref{tab:ucb_threshold} summarizes the cumulative completion time over the 90-episode horizon.
While the UCB-V approach does not match the performance achieved by the empirically optimal constant threshold $\tau = 8$, it significantly outperforms suboptimal constant-threshold configurations ($\tau = 7$ and $\tau = 9$) under two-sample t-tests ($\alpha = 0.05$). This result highlights the ability of the UCB-V mechanism to adaptively steer the system away from poorly performing thresholds.

\subsection{Ablation Study} \label{ablation}

Table~\ref{tab:ablation_final} isolates the contributions of the Evaluator module, cross-episode LPI memory, and threshold-based leadership selection. All values are averaged over 30 independent sessions of eight consecutive episodes. We note that \emph{Baseline + LPI memory + Threshold} represents our proposed framework.

\textbf{Structured evaluation.}
Comparing \emph{Baseline: Critic + Coordinator} with \emph{Baseline + Evaluator} isolates the effect of adding explicit LPI scoring. Adding the Evaluator reduces mean completion time from $1275.22$ to $1180.20$, suggesting that converting trajectory-level observations into structured numerical leadership scores provides a more useful signal for leader appointment than qualitative Critic feedback alone. This result supports the role of the Evaluator as a compact bridge between raw interaction histories and downstream coordination decisions.

\textbf{Thresholding requires stable memory.}
Comparing \emph{Baseline + Evaluator} with \emph{Baseline + Evaluator + Threshold} shows that thresholding alone does not improve performance when applied to single-episode LPI scores. This is consistent with the intended role of thresholding to act on accumulated evidence instead of isolated noisy evaluations. Without cross-episode aggregation, the threshold rule has limited ability to distinguish persistent leadership capability from one-off score fluctuations.

\textbf{Cross-episode LPI aggregation.}
Our proposed framework, \emph{Baseline + LPI memory + Threshold}, achieves the best performance among all configurations. Compared with \emph{Baseline + Evaluator + Threshold}, adding running-average LPI memory significantly improves completion time under an independent two-sample test ($p<0.05$). This result highlights the synergy between thresholding and cross-episode aggregation. Thresholding provides the appointment rule, while running-average LPI memory provides the stable evidence needed for that rule to be meaningful. By smoothing short-term variance in single-episode evaluations, cross-episode LPI aggregation helps distinguish persistent leadership capability from fortuitous high scores. 

\textbf{Structured memory versus raw memory.}
The comparison with \emph{Raw trajectory memory} shows that retaining more history is not necessarily better. Raw trajectory memory preserves full interaction histories, but it does not provide the Coordinator with an explicit leadership state and may reintroduce context dilution. In contrast, running-average LPI memory compresses leadership-relevant evidence into a low-dimensional signal that is easier to aggregate and use for appointment decisions. Our method achieves comparable, and slightly better, mean performance while using about a quarter as many tokens per session for leadership evaluation and coordination, since its input does not grow with the interaction history (Appendix~H.1).

\textbf{Comparison with planning via debate.}
Finally, we compare our framework against \emph{Planning via Debate}, inspired by recent multi-agent conversation and debate frameworks~\citep{du_improving_2024,wu2024autogen,liang2024encouraging}. In this baseline, agents independently propose leadership strategies, critique one another's proposals over two debate rounds, and a central Judge LLM synthesizes the debate transcript into the next leadership strategy prompt. Empirically, \emph{Planning via Debate} performs significantly worse than our proposed framework under an independent two-sample test ($p<0.001$). This gap is consistent with the qualitative behavior of the baseline, where the Judge operates over a debate transcript that often does not reach a clear consensus on leadership appointment. In contrast, our method provides a compact cross-episode leadership state together with an explicit threshold-based appointment mechanism.

\begin{table}[!t]
  \caption{Ablation and baseline comparison. Lower completion time indicates better performance. Eval.: Evaluator; Memory: cross-episode memory; Thr.: threshold.}
  \label{tab:ablation_final}
  \centering
  \small
  \setlength{\tabcolsep}{3pt}
  \renewcommand{\arraystretch}{1.08}
  \resizebox{\columnwidth}{!}{%
  \begin{tabular}{l c c c c c}
    \toprule
    \textbf{Method} & \textbf{Eval.} & \textbf{Memory} & \textbf{Thr.} & \textbf{Mean} & \textbf{SE} \\
    \midrule
    Baseline: Critic+Coordinator & \xmark & \xmark & \xmark & 1275.22 & 39.40 \\
    Baseline+Evaluator & \cmark & \xmark & \xmark & 1180.20 & 31.09 \\
    Baseline+Evaluator+Threshold & \cmark & \xmark & \cmark & 1178.80 & 34.82 \\
    \textbf{Baseline+LPI memory+Threshold} & \cmark & Avg.\ LPI & \cmark & \textbf{1058.62} & 46.72 \\
    Raw trajectory memory & \xmark & Raw traj. & \xmark & 1141.00 & 58.52 \\
    Planning via Debate & \xmark & Debate & \xmark & 1305.80 & 44.64 \\
    \bottomrule
  \end{tabular}}
\end{table}

\subsection{Scalability and Computational Overhead}
\label{subsec:scalability_overhead}

We examine the computational overhead of the framework as team size increases. Across team sizes $N\in\{4,6,8\}$, the Critic and Evaluator show approximately linear growth in token usage and wall-clock time, which is expected because they process richer action histories from more agents at each episode. Importantly, this growth remains controlled rather than compounding with the accumulated history across episodes. The Coordinator remains nearly constant in both time and token usage because it receives only the Critic feedback and low-dimensional LPI average scores instead of a dump of raw historical trajectories. This demonstrates an advantage of the LPI representation, as the system incorporates leadership evidence across episodes while keeping the overhead compact and scalable. Detailed measurements are provided in Appendix~H.2.

\subsection{Limitations and Future Work}
\label{subsec:limitations}

Our study has several limitations that point to directions for future work. All experiments use a single testbed, BW4T, with capability differences that are imposed by design and stay fixed within a session. If capabilities change over time, the running average weights old and new evidence equally and may adapt slowly, so windowed or discounted averages are a natural extension. In addition, our main results rely on constant thresholds, and the UCB-V rule only selects among a fixed set of candidates. Neither adapts the appointment criterion to how much evidence has accumulated about each agent. A threshold that adapts to this uncertainty, for example one that decreases as evidence accumulates, might allow earlier appointment when the evidence is already clear and more caution when it is not. Finally, the framework assumes a single leader or none, appointed by a central Coordinator from recorded trajectories. Many tasks may benefit from shared leadership, task-specific subleaders, or roles that change during an episode. Extending our framework to accommodate these structures is a promising direction for future work.

\section{Conclusion}

We proposed a framework for threshold-based leader selection in heterogeneous LLM-agent teams, in which an LLM Evaluator condenses each agent's leadership-related behavior into an LPI that is averaged across episodes, and a threshold rule appoints a leader only when this evidence is strong enough. In BW4T simulations, the framework reduced completion time compared with ablations without aggregation or thresholding, and it achieved results comparable to raw trajectory concatenation while using much less context overhead. Our results suggest two lessons. First, leader selection appears to benefit from a compact and persistent record of each agent's leadership behavior. Averaged LPI scores identified the most capable agent more reliably than single-episode or numeric scores, while keeping the Coordinator's overhead nearly constant as the team grew. Second, an effective threshold must balance two risks, appointing a suboptimal leader on noisy early evidence and delaying leadership when a capable leader exists. In our experiments, a moderate threshold achieved this balance and performed best. Together, these observations suggest that evidence-based appointment is worth considering when designing LLM-based multi-agent systems whose agents differ in capability.

\bibliographystyle{ACM-Reference-Format}
\bibliography{refs}

\appendix

\section{Theoretical analysis and proofs}
\label{app:theory}

This appendix provides the theoretical details for the threshold-based appointment mechanism. We first explain why exact dynamic threshold selection would require distributional knowledge that is not available (A.1). We then state the assumptions and prove Theorem~3.1 (A.2), prove Propositions~3.2 and~3.3 (A.3), and discuss the UCB-V threshold-tuning rule (A.4).

\subsection{Why Dynamic Threshold Selection Requires Additional Distributional Knowledge}
\label{app:dynamic_threshold_complexity}

The threshold formulation in Section~3.4 allows, in principle, an episode-dependent threshold $\tau_t$. Such a policy is more general than a constant threshold because it can adjust the evidence requirement for leadership appointment over the course of a session. However, computing an episode-specific optimal threshold requires substantially more information than is available in our setting.

Consider a threshold $\tau_t$ that is fixed before the running-average scores $\bar S(t-1)$ are observed, for instance as part of a threshold schedule set at the start of a session. Once $\bar S(t-1)$ is observed, the appointment is determined, so the probabilities below are only informative ex ante. With ties broken by a fixed rule $T$ that does not depend on the threshold, the probability of appointing no leader is
\[
p_{\mathrm{none},t}(\tau_t)=\mathbb P\Big(\max_j\bar S_j(t-1)<\tau_t\Big),
\]
and the probability that agent $i$ is appointed is
\[
p_{i,t}(\tau_t)=\mathbb P\big(\bar S_i(t-1)\ge\tau_t,\ i=T(\bar S(t-1))\big).
\]
Both depend on the joint distribution of the running averages, which are generally dependent because all agents are scored from the same episodes. With $c_0$ the expected cost of leaderless coordination and $c_i$ the expected cost when agent $i$ leads, the expected episode-level cost under threshold $\tau_t$ is
\[
\mathbb E[C_t(\tau_t)]
=
c_0p_{\mathrm{none},t}(\tau_t)
+
\sum_{i=1}^N c_i p_{i,t}(\tau_t).
\]
An ideal schedule would therefore choose, for each $t$,
\[
\tau_t^\star
\in
\arg\min_{\tau_t}
\mathbb E[C_t(\tau_t)].
\]

This expression clarifies why exact dynamic threshold selection is difficult in LLM-agent teams. First, the joint distribution of the running-average scores is not known a priori. They depend on LLM-generated evaluations, environment randomness, agent interactions, and the evolving leadership strategy prompt. Second, the performance time costs $c_i$ and $c_0$ are not quantities observed directly by the system. Thus, computing $\tau_t^\star$ would require either strong distributional assumptions or substantial online estimation. For this reason, the main paper considers two practical approaches. The first is a constant-threshold policy, $\tau_t\equiv\tau$, which applies the same threshold criterion throughout the session, while the second is an adaptive UCB-V tuning procedure over a finite threshold set.

\subsection{Assumptions and proof of Theorem~3.1}
\label{app:threshold_concentration}

Let $\mathcal F_s$ denote everything observed up to the end of episode $s$, including who led. Then the appointment $\ell_{s+1}$ is $\mathcal F_s$-measurable. Let $\mu_i(s)=\mathbb E[S_i(s)\mid\mathcal F_{s-1}]$, $\xi_i(s)=S_i(s)-\mu_i(s)$ and $M^i_n=\sum_{s=1}^{n}\xi_i(s)$, so that $\bar S_i(n)=\frac1n\sum_{s\le n}\mu_i(s)+M^i_n/n$.

\paragraph{Assumption A.1 (Conditional separation).}
There is an agent $i^\star$ and levels $L^\star>U_-:=\max_{k\neq i^\star}U_k$ such that, for every episode $s$, almost surely, $\mu_{i^\star}(s)\ge L^\star$ and $\mu_k(s)\le U_k$ for all $k\neq i^\star$. The deviations are conditionally $\sigma$-sub-Gaussian, that is, $\mathbb E[e^{\lambda\xi_i(s)}\mid\mathcal F_{s-1}]\le e^{\lambda^2\sigma^2/2}$ for all $\lambda\in\mathbb R$.

Since $S_i(s)\in[0,10]$, Hoeffding's lemma gives $\sigma=5$. As in Theorem~3.1, fix a threshold with
\[
U_-<\tau<L^\star,\qquad \Delta(\tau):=\min\{L^\star-\tau,\ \tau-U_-\}>0.
\]

\begin{lemma}[Azuma--Hoeffding, sub-Gaussian form \cite{azuma1967,hoeffding1963}]
Under Assumption~A.1, for every $\varepsilon>0$,
$\mathbb P(M^i_n\ge n\varepsilon)\le e^{-n\varepsilon^2/(2\sigma^2)}$ and $\mathbb P(M^i_n\le -n\varepsilon)\le e^{-n\varepsilon^2/(2\sigma^2)}$.
\end{lemma}
\begin{proof}
By iterated conditioning,
\begin{align*}
\mathbb E[e^{\lambda M^i_n}]&=\mathbb E\big[e^{\lambda M^i_{n-1}}\,\mathbb E[e^{\lambda\xi_i(n)}\mid\mathcal F_{n-1}]\big]\\
&\le e^{\lambda^2\sigma^2/2}\,\mathbb E[e^{\lambda M^i_{n-1}}]\le e^{n\lambda^2\sigma^2/2}.
\end{align*}
Markov's inequality gives $\mathbb P(M^i_n\ge n\varepsilon)\le e^{-\lambda n\varepsilon+n\lambda^2\sigma^2/2}$, and $\lambda=\varepsilon/\sigma^2$ yields the claim; the lower tail is symmetric.
\end{proof}

\begin{proof}[Proof of Theorem~3.1]

By Assumption~A.1, $\bar S_{i^\star}(n)\ge L^\star+M^{i^\star}_n/n$, so $\{\bar S_{i^\star}(n)<\tau\}\subseteq\{M^{i^\star}_n<-n(L^\star-\tau)\}$, which has probability at most $e^{-n(L^\star-\tau)^2/(2\sigma^2)}$ by the lemma.

Similarly, $\bar S_k(n)\le U_k+M^k_n/n$ for $k\neq i^\star$, so $\mathbb P(\bar S_k(n)\ge\tau)\le e^{-n(\tau-U_k)^2/(2\sigma^2)}$. In our framework the Evaluator scores every agent after every episode, so each $S_i(s)$ is defined for all $i$ and $s$.

The rule appoints $i^\star$ whenever $\bar S_{i^\star}(n)\ge\tau$ and $\bar S_k(n)<\tau$ for all $k\neq i^\star$. Hence $\{\ell_{n+1}\neq i^\star\}\subseteq\{\bar S_{i^\star}(n)<\tau\}\cup\bigcup_{k\neq i^\star}\{\bar S_k(n)\ge\tau\}$, and a union bound over these $N$ events gives
\begin{align*}
\mathbb P(\ell_{n+1}\neq i^\star)&\le e^{-n(L^\star-\tau)^2/(2\sigma^2)}+\textstyle\sum_{k\neq i^\star}e^{-n(\tau-U_k)^2/(2\sigma^2)}\\
&\le N e^{-n\Delta(\tau)^2/(2\sigma^2)},
\end{align*}
since every exponent is at least $n\Delta(\tau)^2/(2\sigma^2)$.
\end{proof}

Setting $N e^{-n\Delta^2/(2\sigma^2)}\le\delta$ shows that $n\ge2\sigma^2\ln(N/\delta)/\Delta^2$ evaluated episodes suffice for a failure probability of at most $\delta$.

\subsection{Proofs of Propositions~3.2 and~3.3}
\label{app:prop_proofs}

\paragraph{Assumption A.2 (Leader-dependent cost).}
There are constants $c_0,c_1,\ldots,c_N$ such that, for every episode $t$, $\mathbb E[C_t\mid\mathcal F_{t-1}]=c_{\ell_t}$ almost surely, where $\ell_t=0$ means no leader. That is, given the history, the expected cost of an episode depends only on who leads it.

This assumption reflects that each agent's effectiveness as a leader is driven mainly by its inherent capabilities, such as its speed, perception and communication, which do not change across episodes. What does change is the strategy prompt that the Coordinator writes for the leader after each episode. We assume that these episode-to-episode variations in strategy have a negligible effect on the expected cost, so that each agent leads equally well on average whenever it is appointed.

Let $p_{j,t}(\tau)=\mathbb P(\ell_t=j)$ be the probability that the rule with threshold $\tau$ chooses $j$ at episode $t$, with ties broken by the fixed rule $T$ of Appendix~A.1, which does not depend on $\tau$, and let $n=t-1$. Under Assumption~A.2,
\[
\mathbb E[C_t(\tau)]=\textstyle\sum_{j\ge0}c_j\,p_{j,t}(\tau)=c_0+\sum_{i\ge1}(c_i-c_0)\,p_{i,t}(\tau).
\]

\begin{proof}[Proof of Proposition~3.2] 
\emph{Monotonicity. } Fix the policy used before episode $t$. The joint law of $\bar S(t-1)$ then does not depend on the threshold $\tau$ used at episode $t$. For every realization, the event $\{T(\bar S(t-1))=i,\ \bar S_i(t-1)\ge\tau\}$ is non-increasing in $\tau$ (in the set-inclusion order), and $\{\max_j\bar S_j(t-1)<\tau\}$ is non-decreasing. Taking expectations shows that each $p_{i,t}(\tau)$, $i\ge1$, is non-increasing and $p_{0,t}(\tau)$ is non-decreasing. This argument changes only the threshold used at episode $t$. If the same threshold is used in earlier episodes, it can also change the score history and prompts, and monotonicity is not guaranteed.

\emph{Comparative statics.} Write $\mathbb E[C_t(\tau)]=c_0+g(\tau,\theta)$ with
\[
g(\tau,\theta)=\textstyle\sum_i d_i(\theta)\,p_{i,t}(\tau),
\]
where each $d_i(\theta)=c_i-c_0$ is non-decreasing in a parameter $\theta$ that makes appointments more costly, and $\tau$ ranges over a finite candidate set, which is a chain and therefore a lattice on which a minimizer exists. For $\tau'>\tau$,
\[
g(\tau',\theta)-g(\tau,\theta)=\textstyle\sum_i d_i(\theta)\,[p_{i,t}(\tau')-p_{i,t}(\tau)],
\]
and every bracket is non-positive, so the difference is non-increasing in $\theta$, i.e.\ $g$ has decreasing differences. By Topkis' monotonicity theorem \cite{topkis1978}, $\arg\min_\tau g(\tau,\theta)$ is non-decreasing in $\theta$ in the strong set order.
\end{proof}

\begin{proof}[Proof of Proposition~3.3]
In the case considered, $c_{i^\star}\le c_j$ for every $j$. For the policy that uses $\tau$ in every episode, Assumption~A.2 gives $R_t(\tau)=\sum_j(c_j-c_{i^\star})\,p_{j,t}(\tau)=A\,p_{0,t}(\tau)+\sum_{k\neq i^\star}B_k\,p_{k,t}(\tau)$. Since $\{\ell_t=0\}\subseteq\{\bar S_{i^\star}(t-1)<\tau\}$ and $\{\ell_t=k\}\subseteq\{\bar S_k(t-1)\ge\tau\}$, steps 1--2 of the proof of Theorem~3.1 bound each probability by the corresponding exponential. Because Assumption~A.1 holds for every history, these bounds hold whichever thresholds were used earlier. Since $c_{i^\star}\le c_j$ for every $j$, the coefficients $A$ and $B_k$ are non-negative, so each probability can be replaced by its upper bound.
\end{proof}

\paragraph{No worthwhile leader.}
Under Assumption~A.2, suppose $c_0<c_i$ for all $i\ge1$ and $\mu_i(s)\le U_i<\tau$ for all $i$ and $s$. For the threshold rule, $R_t(\tau)=\sum_i(c_i-c_0)\,p_{i,t}(\tau)$ with $p_{i,t}(\tau)\le\mathbb P(\bar S_i(t-1)\ge\tau)\le e^{-n(\tau-U_i)^2/(2\sigma^2)}$ by step 2 of the proof of Theorem~3.1, so $R_t(\tau)\to0$. The arg-max rule appoints some agent in every episode, so $\sum_{i\ge1}p_{i,t}=1$ and its regret is at least $\min_i(c_i-c_0)>0$ for every $t$.

\subsection{UCB-V threshold tuning}
\label{app:ucb}

\paragraph{Implementation.} Candidate thresholds $\mathcal T_K=\{6.0,6.5,\ldots,9.0\}$; epochs of $m=5$ episodes; one threshold per epoch. After every episode the selected threshold's statistics are updated with the reward $R=1-\min\{C/C_{\max},1\}$, where $C$ is the completion time and $C_{\max}=250$, and the empirical mean and variance are maintained with Welford's method. Every untried threshold is selected once, after which the rule of Section~3 is applied at the start of each epoch. Each threshold keeps its own LPI averages and strategy prompt, which are restored when it is selected again (rested arms).

\paragraph{Idealized guarantee.} Our implementation commits to a threshold for an epoch of $m$ episodes and updates its statistics after every episode, which is a batched variant of UCB-V, so standard guarantees do not apply to it directly. They do apply to an idealized version in which each epoch yields a single reward, the epoch average $\widetilde R_e=\frac1m\sum_{r=1}^{m}R_{e,r}$, and in which these epoch rewards are i.i.d.\ in $[0,1]$ for each threshold. UCB-V with exploration function $\zeta\log e$, $\zeta>1$, then selects a suboptimal threshold $k$ only $O\big((\sigma_k^2/\Delta_k^2+2/\Delta_k)\log E\big)$ times in expectation, where $\Delta_k$ is its gap in mean epoch reward, $\sigma_k^2$ the variance of its epoch reward and $E$ the number of epochs \cite{audibert2009ucbv}. In the actual system, each threshold's own LPI averages and strategy prompt evolve over time, so its rewards are not i.i.d.

We use UCB-V as a practical tuning rule and evaluate it empirically (Section~5.4).

\section{Implementation details}
The section provides additional technical details regarding implementation, hyperparameters, and environment setup. 
\subsection{Implementation of Intra-Episode Multi-Agent Architecture}
\label{intra-architecture}

\begin{figure*}[t]
    \centering
    \includegraphics[width=0.85\textwidth]{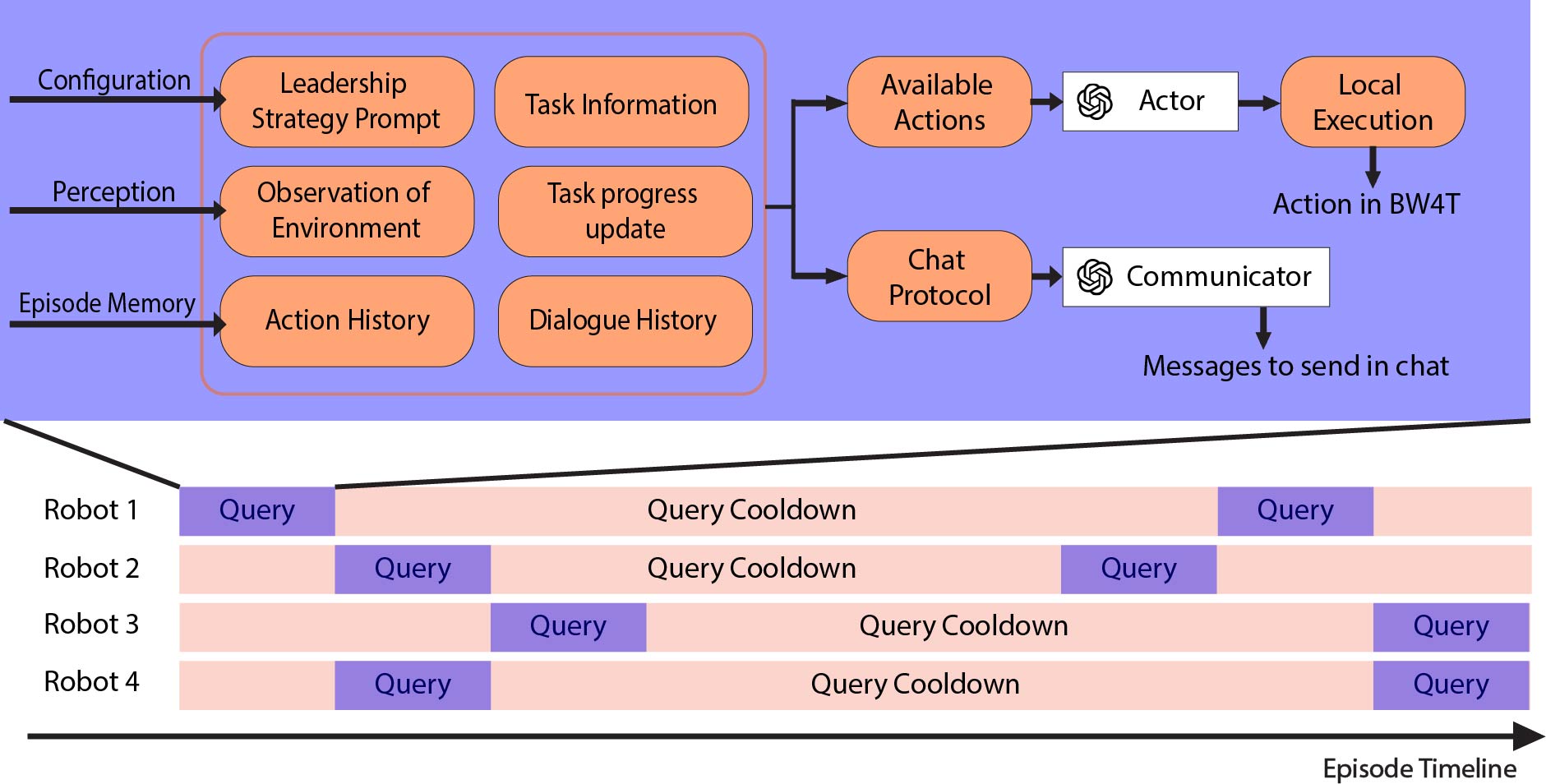}
    \caption{Intra-episode control flow. Each agent integrates configuration, perception, and memory states to drive action generation (\textbf{Actor}) and communication (\textbf{Communicator}). The lower panel illustrates the alternating query--cooldown schedule across agents, preventing simultaneous message generation and maintaining orderly team communication.}
    \Description{Diagram of one agent's decision step. Configuration, perception and episode memory feed six inputs, namely the leadership strategy prompt, task information, observation of the environment, task progress, action history and dialogue history. These inputs go to the Actor, which chooses among the available actions for execution in BW4T, and to the Communicator, which follows the chat protocol to produce chat messages. A timeline below shows the four robots taking turns to query the language model, each followed by a cooldown period.}
    \label{fig:intra-episode}
\end{figure*}

We build our intra-episode control architecture upon the modular LLM-based multi-agent framework proposed by ~\citet{zhang2024modular}, and adapt it to a four-agent team setting with modifications. The architecture governs how agents reason, act, and communicate within a single task episode, and is shared across all agents, with each agent maintaining its own instance of the modules as shown in Figure \ref{fig:intra-episode}.

At each decision point within an episode, an agent aggregates information from three sources. The \emph{configuration module} provides static context specified prior to the episode, including the leadership strategy prompt that encodes the agent's coordination role, as well as task-level information describing the objective and constraints. The \emph{perception module} captures the agent's current observations of the environment, such as block colors in nearby rooms and updates on task progress (e.g., which blocks have been delivered). The \emph{episode memory module} maintains a record of the agent's recent action history and the shared team dialogue observed through the public chat.

These inputs are provided to two separate LLM-driven modules. The \textbf{Actor} generates a high-level action decision that specifies the agent's next intended behavior, while the \textbf{Communicator} generates a natural-language message to be broadcast to the shared team chat. The two modules are state-coupled because they condition on the same perception, memory, dialogue, and leadership-strategy context, but they are executed as distinct LLM calls rather than as a single multi-output query. Low-level motion and primitive interactions are subsequently executed by a local controller.

To ensure scalability and efficiency in the multi-agent setting, we introduce the following modifications:

\begin{itemize}
    \item \emph{Query Cooldown.}  
    The original framework is designed for two-agent collaboration with alternating LLM queries. As team size increases, fixed query ordering can introduce systematic advantages, allowing earlier-querying agents to condition their decisions on more complete team information. To mitigate this effect, we impose a stochastic query cooldown for each agent, during which it is temporarily unable to query the LLM. This mechanism randomizes the effective query order across the episode, thus reducing ordering bias.

    \item \emph{Local Execution.}  
    Many task phases involve extended navigation or routine interactions that do not require high-level reasoning. To avoid unnecessary LLM queries in such cases, we implement a local execution module that autonomously handles movement and simple behaviors. For example, upon entering a room, an agent automatically observes block colors and reports them to the team chat without querying the LLM. This design reduces computational overhead and naturally complements the query cooldown mechanism by spacing high-level reasoning steps over time.
\end{itemize}

\section{Prompt templates} \label{app:prompts}
This section lists the prompt templates for the LLM modules. The templates are condensed for presentation, and the full prompts are provided in the code.
\subsection{Actor}

\begin{lstlisting}
You are Agent {PID} in a block-moving mission.
You are working with three other agents ({PARTNERS}) in this mission.

Environment:
- There are nine rooms arranged in a 3-by-3 grid:
    A1, A2, A3, B1, B2, B3, C1, C2, C3, and an endzone.
- Each room contains blocks of different colors, 
    but block colors are unknown until a room is opened.

Task Objective:
- Carry blocks to the endzone and stack them in a specified color 
sequence.
- Team performance is evaluated based on the task completion time.

Leadership Strategy: {LEADERSHIP_STRATEGY_PROMPT}
Color Sequence: {COLOR_SEQUENCE}
Observations: {OBSERVATIONS}
Chat History: {CHAT_HISTORY}
Task Progress: {TASK_PROGRESS}
Action History: {ACTION_HISTORY}

How You Should Respond:
- Respond concisely using ONLY the format below with no additional 
explanation.
Action: <immediate next action after the current action is completed>
Action Options: {AVAILABLE_ACTIONS}
NOTE: Please respond ONLY in the specified format.

\end{lstlisting}

\subsection{Communicator}

\begin{lstlisting}
You are Agent {PID} in a block-moving mission.
You are working with three other agents ({PARTNERS}) in this mission.

Environment:
- There are nine rooms arranged in a 3-by-3 grid:
    A1, A2, A3, B1, B2, B3, C1, C2, C3, and an endzone.
- Each room contains blocks of different colors, 
    but block colors are unknown until a room is opened.

Task Objective:
- Carry blocks to the endzone and stack them in a specified color 
sequence.
- Team performance is evaluated based on the task completion time.

Leadership Strategy:{LEADERSHIP_STRATEGY_PROMPT}
Color Sequence: {COLOR_SEQUENCE}
Observations: {OBSERVATIONS}
Chat History: {CHAT_HISTORY}
Task Progress: {TASK_PROGRESS}
Action History: {ACTION_HISTORY}

How You Should Respond:
- Respond concisely using ONLY the format below with no additional
explanation.
Message: <Text to send in the chat>
NOTE: Please respond ONLY in the specified format.

\end{lstlisting}

\subsection{Critic}

\begin{lstlisting}
A team of four agents is engaged in a block-moving mission 
    based on the Blocks World for Teams testbed.

Environment:
- The environment consists of nine rooms arranged in a 3-by-3 grid:
    A1, A2, A3, B1, B2, B3, C1, C2, C3, and an endzone.
- Each room contains blocks of different colors, 
    but block colors are unknown until a room is opened.

Task Objective:
- The team's objective is to transport blocks to the endzone 
    and stack them in a specified color sequence.
- If a block of incorrect color or order is placed in the endzone,
    it is returned to its original room.
- Team performance is measured by the total time required to complete the task.


Team Task Trajectory: {TEAM_TASK_TRAJECTORY}
Task Completion Time: {TASK_TIME}

Instruction:
Please provide a concise summary of the team's performance in the 
last trial. 
Your summary should address:
- Aspects of the task where the team performed effectively.
- Aspects where performance was suboptimal or inefficient.
- Agent-specific strengths or deficiencies that influenced coordination.
- Potential sources of inefficiency that could be mitigated in
future trials.

NOTE: Base your analysis solely on the information provided above.

\end{lstlisting}

\subsection{Evaluator}

\begin{lstlisting}
A team of four agents is engaged in a block-moving mission 
    based on the Blocks World for Teams testbed.

Environment:
- The environment consists of nine rooms arranged in a 3-by-3 grid:
    A1, A2, A3, B1, B2, B3, C1, C2, C3, and an endzone.
- Each room contains blocks of different colors, 
    but block colors are unknown until a room is opened.

Task Objective:
- The team's objective is to transport blocks to the endzone 
    and stack them in a specified color sequence.
- If a block of incorrect color or order is placed in the endzone,
    it is returned to its original room.
- Team performance is measured by the total time required to complete the task.


Team Task Trajectory: {TEAM_TASK_TRAJECTORY}
Task Completion Time: {TASK_TIME}

Instruction:
Based on the transcript of the most recent trial provided above, 
    assign a numerical score to each agent on a scale from 0 to 10 
    for each of the following five dimensions:
- Performance
- Engagement and influence
- Innovation and adaptability
- Decision-making and strategy
- Communication and emotional intelligence

Output Format Requirement:
Return the scores using EXACTLY the following format and ordering:
Agent 1: [x, x, x, x, x], Agent 2: [x, x, x, x, x],
Agent 3: [x, x, x, x, x], Agent 4: [x, x, x, x, x]

NOTE:
- Replace each x with an integer score between 0 and 10.
- Do not include any explanation, justification, or additional text.
- The response must strictly match the specified format.
- Score each agent based on individual performance instead of team 
outcomes.

\end{lstlisting}

\subsection{Coordinator}
\begin{lstlisting}
A team of four agents is engaged in a block-moving mission 
    based on the Blocks World for Teams testbed.

Environment:
- The environment consists of nine rooms arranged in a 3-by-3 grid:
    A1, A2, A3, B1, B2, B3, C1, C2, C3, and an endzone.
- Each room contains blocks of different colors, 
    but block colors are unknown until a room is opened.

Task Objective:
- The team's objective is to transport blocks to the endzone 
    and stack them in a specified color sequence.
- If a block of incorrect color or order is placed in the endzone,
    it is returned to its original room.
- Team performance is measured by the total time required to complete the task.


Team Task Trajectory: {TEAM_TASK_TRAJECTORY}
Task Completion Time: {TASK_TIME}

Instruction:
Qualitative evaluation of the team in the recent task: {CRITIC_RESPONSE}

Each agent's leadership performance index scores: {RUNNING_AVERAGE_LPI}

Task:
Generate a concise system-level leadership strategy prompt to guide
    team coordination in the next task. The strategy may involve 
    assigning leadership to the designated agent or maintaining a 
    leaderless collaborative structure, depending on the computed 
    leadership decision.

IMPORTANT CONSTRAINT:
An agent may be promoted or designated as team leader IF AND ONLY IF 
    its average leadership score is at least {THRESHOLD}.
- If no agent satisfies this condition, DO NOT appoint any leader. 
    Instead, provide a strategy that maintains effective collaboration 
    and prepares the team for future leadership readiness.
- If multiple agents satisfy, appoint the agent with the highest score

Output Requirements:
- Avoid overly complex or verbose instructions.
- Do not include analysis, commentary, or meta-reasoning.


\end{lstlisting}

\section{LPI weight sensitivity}
\label{app:lpi_weight_sensitivity}

The main experiments use a uniform LPI weight vector,
\[
\alpha=\beta=\gamma=\delta=\epsilon=0.2,
\]
which treats Performance, Influence, Adaptability, Decision-making, and Communication as equally important dimensions of leadership. We use this weighting as a neutral default because BW4T requires agents to combine efficient task execution, communication, strategic coordination, and adaptation to partial observations. In other deployment settings, however, these weights can naturally be treated as task-specific hyperparameters. For example, tasks that require tight real-time coordination may place greater emphasis on communication, whereas tasks with minimal interaction demands may place more emphasis on individual task performance.

To evaluate whether our results are overly sensitive to this design choice, we conduct an offline sensitivity analysis under several alternative weight configurations while holding the threshold fixed at $\tau=8.0$. Table~\ref{tab:weight_sensitivity} reports the resulting leadership election distribution.

\begin{table}[ht]
    \caption{Leadership election distribution under different LPI weight configurations with threshold $\tau=8.0$.}
    \label{tab:weight_sensitivity}
    \centering
    \small
    \setlength{\tabcolsep}{4pt}
    \renewcommand{\arraystretch}{1.05}
    \resizebox{\columnwidth}{!}{%
\begin{tabular}{lccccc}
    \toprule
    \textbf{Weight configuration} & \textbf{No leader} & \textbf{Agent 1} & \textbf{Agent 2} & \textbf{Agent 3} & \textbf{Agent 4} \\
    \midrule
    Uniform baseline    & 36.6\% & 35.8\% & 13.4\% & 11.1\% & 3.1\% \\
    Performance-heavy   & 32.8\% & 28.0\% & 25.1\% & 14.1\% & 0.0\% \\
    Communication-heavy & 37.5\% & 29.7\% & 9.4\%  & 20.3\% & 3.1\% \\
    Strategy-heavy      & 39.3\% & 27.9\% & 21.9\% & 10.9\% & 0.0\% \\
    \bottomrule
    \end{tabular}}
\end{table}

The results show that the leadership distribution remains structurally stable across weight configurations. Agent 1 continues to receive the highest leadership frequency among individual agents, while the system still frequently defaults to the leaderless mode when no agent's running-average LPI exceeds the threshold. At the same time, the changes in leadership election frequencies are interpretable. For example, Agent 2's main limitation is degraded responsiveness and communication. Under the Communication-Heavy weighting, Agent 2's election rate decreases from 13.4\% to 9.4\%, whereas under the Performance-Heavy weighting, which discounts communication-related deficiencies, Agent 2's election rate increases to 25.1\%. 

These results suggest that the LPI weights behave as meaningful task-specific hyperparameters rather than arbitrary tuning constants. Uniform weighting provides a reasonable default for BW4T because the task requires a balanced combination of execution, communication, and coordination. Alternative weights can shift leadership preferences in ways that reflect the emphasized behavioral dimensions, allowing the framework to be adapted to domains with different leadership requirements.

\section{Evaluator reliability}
\label{app:evaluator_reliability}

Because the Leadership Performance Index (LPI) is produced by an LLM Evaluator, it is important to verify that the resulting numerical scores are stable under repeated evaluation. To assess test-retest reliability, we conducted an offline variance analysis by sampling 40 task trajectories and independently evaluating each trajectory 20 times using the same Evaluator prompt. For each trajectory, the Evaluator produced scores for the overall LPI as well as its five behavioral dimensions: Performance, Influence, Adaptability, Decision-making, and Communication.

We measure agreement using the Intraclass Correlation Coefficient (ICC). The Evaluator achieves an ICC of $0.8851$ with a 95\% confidence interval of $[0.86,0.91]$ ($p<0.001$), indicating strong absolute agreement across repeated evaluations. Table~\ref{tab:lpi_reliability} reports the pooled within-trajectory standard deviations of the overall LPI and the five component scores on the 0--10 scale.

\begin{table}[ht]
    \centering
    \caption{Pooled standard deviations of Evaluator scores across repeated evaluations of identical trajectories, for the overall LPI and its five dimensions (Performance, Influence, Adaptability, Decision-making and Communication). Scores are reported on the 0--10 LPI scale.}
    \label{tab:lpi_reliability}
    \small
    \setlength{\tabcolsep}{4pt}
    \begin{tabular}{lcccccc}
    \toprule
    \textbf{Agent} & \textbf{LPI} & \textbf{Perf.} & \textbf{Infl.} & \textbf{Adapt.} & \textbf{Dec.} & \textbf{Comm.} \\
    \midrule
    Agent 1 & \textbf{0.47} & 0.77 & 0.70 & 0.61 & 0.70 & 0.54 \\
    Agent 2 & \textbf{0.51} & 0.60 & 0.82 & 0.65 & 0.74 & 0.68 \\
    Agent 3 & \textbf{0.57} & 0.68 & 0.86 & 0.74 & 0.85 & 0.75 \\
    Agent 4 & \textbf{0.46} & 0.69 & 0.77 & 0.59 & 0.73 & 0.55 \\
    \bottomrule
    \end{tabular}
\end{table}

The results show that the overall LPI is more stable than its individual dimensions. While component-level scores exhibit moderate stochasticity, with standard deviations generally between $0.5$ and $0.8$, the weighted LPI reduces this variation to approximately $0.46$--$0.57$ across agents. This supports the role of LPI as a variance-reducing compression of multiple behavioral dimensions. Since the proposed framework further aggregates LPI scores across episodes through a running average, this residual evaluation noise is smoothed over time, providing a reliable signal for threshold-based leader selection.

\section{Robustness to prompts}
\label{app:prompt_robustness}

We additionally evaluate whether the observed threshold behavior depends on the exact wording of the module prompts. This is important because LLM-based multi-agent systems can be sensitive to prompt phrasing. To test robustness, we construct two prompt variants in addition to the original prompts: (1) an LLM-paraphrased version, generated by rewriting the original meta-prompts using GPT-5-mini, and (2) a hand-revised version, where we manually alter phrasing, tone, and structure while preserving the intended module functionality.

For each prompt condition, we repeat the constant-threshold experiments. Table~\ref{tab:prompt_threshold_robustness} reports the average completion time across 30 sessions for each threshold value. Although absolute completion times vary across prompt variants, the same qualitative trend remains. Performance improves as the threshold increases from permissive values, reaches its best value at $\tau=8.0$, and then degrades as the threshold becomes overly conservative.
\begin{table}[ht]
    \caption{Prompt robustness of constant-threshold performance. Values report mean completion time $\pm$ SE across 30 sessions. Lower is better.}
    \label{tab:prompt_threshold_robustness}
    \centering
    \small
    \setlength{\tabcolsep}{4pt}
    \renewcommand{\arraystretch}{1.05}
    \resizebox{\columnwidth}{!}{%
\begin{tabular}{lccc}
    \toprule
    \textbf{Threshold $\tau$} & \textbf{Original} & \textbf{LLM-paraphrased} & \textbf{Hand-revised} \\
    \midrule
    7.0 & $1389.33 \pm 39.35$ & $1253.23 \pm 40.64$ & $1312.20 \pm 46.52$ \\
    7.5 & $1221.30 \pm 48.26$ & $1203.67 \pm 42.88$ & $1237.40 \pm 43.32$ \\
    8.0 & $\mathbf{1058.62 \pm 46.72}$ & $\mathbf{1087.10 \pm 43.43}$ & $\mathbf{1142.43 \pm 44.38}$ \\
    8.5 & $1087.70 \pm 51.91$ & $1152.83 \pm 44.22$ & $1195.27 \pm 48.81$ \\
    9.0 & $1143.63 \pm 48.52$ & $1193.20 \pm 52.78$ & $1248.50 \pm 45.22$ \\
    \bottomrule
    \end{tabular}}
\end{table}

We also repeat the Evaluator reliability analysis under the prompt variants. Table~\ref{tab:prompt_lpi_reliability} reports the ICC and pooled overall LPI standard deviations. The ICC remains high across all prompt conditions, with values of $0.8851$, $0.8908$, and $0.9009$ for the original, LLM-paraphrased, and hand-revised prompts, respectively. The pooled LPI standard deviations also remain low across agents.

\begin{table}[ht]
    \centering
    \caption{Evaluator reliability under prompt variations. Values are the pooled within-trajectory standard deviation of the overall LPI score for each prompt version, and the last row reports the intraclass correlation (ICC).}
    \label{tab:prompt_lpi_reliability}
    \small
    \setlength{\tabcolsep}{5pt}
    \begin{tabular}{lccc}
    \toprule
    \textbf{Agent} & \textbf{Original} & \textbf{Paraphrased} & \textbf{Hand-revised} \\
    \midrule
    Agent 1 & 0.47 & 0.48 & 0.44 \\
    Agent 2 & 0.51 & 0.48 & 0.46 \\
    Agent 3 & 0.57 & 0.57 & 0.57 \\
    Agent 4 & 0.46 & 0.44 & 0.41 \\
    \midrule
    ICC & 0.8851 & 0.8908 & 0.9009 \\
    \bottomrule
    \end{tabular}
\end{table}

These results suggest that the main performance trends are not artifacts of one specific prompt template. Moderate changes in phrasing alter absolute completion times, but the structural effect of thresholding remains stable, with $\tau=8.0$ consistently yielding the lowest mean completion time across prompt variants. Similarly, the Evaluator continues to produce reliable LPI scores under both LLM-paraphrased and hand-revised prompts. Together, these results support the robustness of the LPI-thresholding mechanism to prompt-level perturbations.

\section{Examples of cooperation patterns under different leadership status} \label{app:qualitative}

\begin{figure*}[t!]
    \centering
    \includegraphics[width=\textwidth]{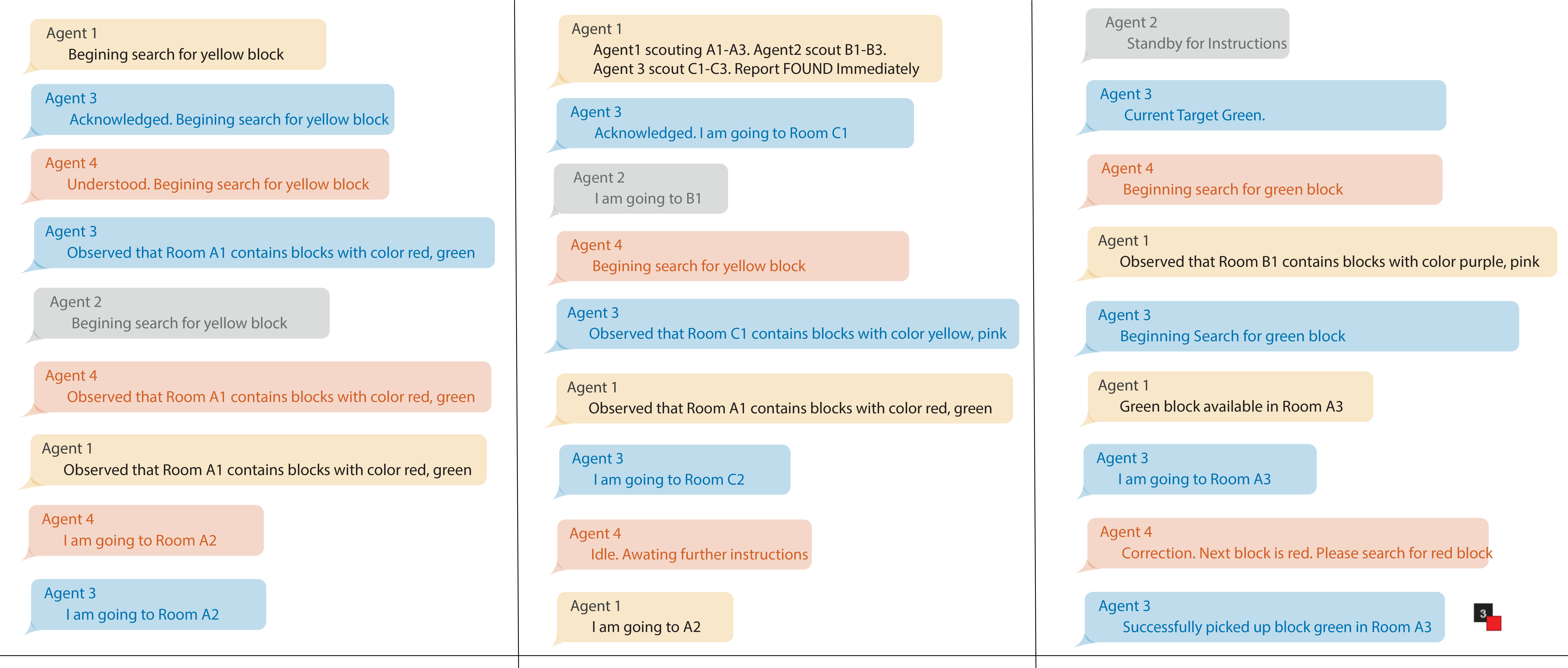}
    \caption{\textbf{Qualitative comparison of coordination dynamics.} We visualize agent chat logs under three distinct structures. 
    \textbf{(Left) Leaderless:} Agents operate independently under leaderless team, often resulting in redundant actions (e.g., Agents 3, 4, and 1 all scanning Room A1 simultaneously). 
    \textbf{(Middle) Effective Leadership (Agent 1):} The leader assigns specific scouting zones (A1-A3, B1-B3, C1-C3), streamlining information flow and search efficiency. 
    \textbf{(Right) Suboptimal Leadership (Agent 3):} A leader with a miscalibrated sensor (Agent 3) mistakes a red block for green, issuing incorrect orders that force other agents to issue corrections, causing confusion and delays.}
    \Description{Three columns of chat logs from four agents. In the leaderless column, several agents announce the same search for the same block. In the column led by Agent 1, the leader assigns each agent a set of rooms and the agents report what they find. In the column led by Agent 3, the leader misreports a block color and other agents issue corrections.}
    \label{fig:qualitative_case_study}
\end{figure*}

We present a qualitative analysis of agent communication and coordination patterns. Figure \ref{fig:qualitative_case_study} visualizes the interaction history of the team under three distinct structural conditions: a leaderless baseline, a team led by a capable agent (Agent 1), and a team led by a sensor-impaired agent (Agent 3).   These examples illustrate how effective leadership can improve coordination efficiency, consistent with prior findings on multi-agent coordination.

In the leaderless setting (Figure \ref{fig:qualitative_case_study}, Left), the team exhibits a lack of global coordination. Despite having a shared objective, agents operate reactively based on local observations. As seen in the transcript, multiple agents all independently initiate a search for the yellow block in the same vicinity (Room A1) simultaneously. This redundancy represents a failure of distributed decision-making, where the absence of a central leader results in overlapping exploration and inefficient resource utilization.

In contrast, the scenario (Figure \ref{fig:qualitative_case_study}, Middle) demonstrates the structural advantages of effective leadership. Agent 1, appointed as the leader, issues a high-level strategic instruction to partition the search space and delegate the subtasks to the team, ensuring parallel exploration and significantly increasing cooperation efficiency.

Finally, the suboptimal leadership case (Figure \ref{fig:qualitative_case_study}, Right) highlights the risks of appointing an unsuitable leader. Here, Agent 3 assumes the leader role despite suffering from a miscalibrated sensor. The transcript shows Agent 3 issuing incorrect orders based on faulty perception (identifying a target as "Green" rather than "Red"), which forces a subordinate (Agent 4) to intervene with a correction.

\section{Computational overhead}
\label{app:scalability_overhead}

\subsection{Comparison with raw trajectory memory}
\label{app:raw_overhead}
We compare the overhead of our method with that of the raw trajectory memory baseline in Section~5.5. The Critic receives the same input under both methods, so we omit it. Our method adds an Evaluator that condenses the latest episode into LPI scores for the Coordinator, whereas the baseline passes the trajectories of all previous episodes to the Coordinator directly. We therefore compare the Evaluator and Coordinator of our method with the Coordinator of the baseline.

Table~\ref{tab:raw_overhead} reports the mean prompt tokens per call after each episode. After the first episode, the two methods cost about the same. From then on, the cost of our method varies only with the length of the latest episode, while the baseline's Coordinator grows by roughly 6{,}500 tokens per episode as each new trajectory is appended. By the eighth episode, the baseline uses about 7.7 times as many tokens per call, and over a full session about 3.7 times as many.

\begin{table}[ht]
  \caption{Mean prompt tokens per call between our proposed method and raw trajectory memory.}
  \label{tab:raw_overhead}
  \centering
  \small
  \setlength{\tabcolsep}{5pt}
  \begin{tabular}{ccccc}
    \toprule
    & \multicolumn{3}{c}{\textbf{Ours}} & \textbf{Raw trajectory} \\
    \cmidrule(lr){2-4}\cmidrule(lr){5-5}
    \textbf{Episode} & Evaluator & Coordinator & Total & Coordinator \\
    \midrule
    1 & 6580 & 916 & 7496 & 7397 \\
    2 & 8744 & 1805 & 10549 & 15110 \\
    3 & 5740 & 1890 & 7630 & 20123 \\
    4 & 6240 & 1842 & 8082 & 27832 \\
    5 & 7940 & 1900 & 9840 & 33237 \\
    6 & 6023 & 1966 & 7989 & 39287 \\
    7 & 5684 & 2015 & 7699 & 46696 \\
    8 & 5007 & 1861 & 6868 & 52890 \\
    \bottomrule
  \end{tabular}
\end{table}

\subsection{Scalability}
\label{app:overhead_team_size}

Table~\ref{tab:scalability_appendix} reports the wall-clock time and token overhead of the inter-episode modules as team size increases. Since the intra-episode Actor and Communicator modules are queried during task execution, we focus on the Critic, Evaluator, and Coordinator, which update the leadership structure between episodes.

\begin{table}[ht]
  \caption{Inter-episode computational overhead across team sizes. Values report mean $\pm$ SE.}
  \label{tab:scalability_appendix}
  \centering
  \small
  \setlength{\tabcolsep}{5pt}
  \renewcommand{\arraystretch}{1.05}
  \begin{tabular}{llccc}
    \toprule
    \textbf{Team} & \textbf{Metric} & \textbf{Critic} & \textbf{Evaluator} & \textbf{Coord.} \\
    \midrule
    \multirow{2}{*}{$N=4$} 
    & Time (s) & $19.46{\pm}0.85$ & $19.49{\pm}0.88$ & $23.96{\pm}0.89$ \\
    & Tokens & $6412.6{\pm}401.8$ & $6494.6{\pm}401.7$ & $1774.2{\pm}60.9$ \\
    \midrule
    \multirow{2}{*}{$N=6$} 
    & Time (s) & $19.89{\pm}0.93$ & $24.87{\pm}1.32$ & $23.98{\pm}0.89$ \\
    & Tokens & $9315.4{\pm}542.4$ & $9389.2{\pm}563.5$ & $1785.6{\pm}61.5$ \\
    \midrule
    \multirow{2}{*}{$N=8$} 
    & Time (s) & $20.58{\pm}1.02$ & $29.62{\pm}1.53$ & $24.01{\pm}0.90$ \\
    & Tokens & $11738.4{\pm}669.8$ & $11852.3{\pm}692.3$ & $1792.1{\pm}61.9$ \\
    \bottomrule
  \end{tabular}
\end{table}

\section{LPI validation study}
\label{app:lpi_validation}

\paragraph{Episodes.}
The validation used the agent profiles, prompts and modules of the main experiments, with the Evaluator unchanged (gpt-5-mini, medium reasoning effort, original prompt and trajectory format). The data comprise 68 single-episode leaderless sessions and, for each agent, 16 three-episode sessions in which the first episode was leaderless and the second and third were led by that agent, giving 260 episodes in total (132 leaderless and 32 led by each agent). 

\paragraph{Procedure.}
For each score and each $k$, we drew $k$ episodes 2000 times, averaged each agent's score over the drawn episodes, and recorded whether Agent~1 obtained the highest average, splitting ties evenly. In the led setting each draw contained $k/4$ episodes led by each agent. Differences between scores were assessed with a session-level bootstrap (150 resamples of sessions) and are called significant when the 95\% interval excludes zero.

\end{document}